\documentclass[11pt]{article}

\usepackage[letterpaper,margin=1in]{geometry}
\usepackage[T1]{fontenc}
\usepackage{lmodern}
\usepackage{microtype}
\usepackage{amsmath}
\usepackage{booktabs}
\usepackage{array}
\usepackage{tabularx}
\usepackage{longtable}
\usepackage{ragged2e}
\usepackage{caption}
\usepackage{xurl}
\usepackage{xcolor}
\usepackage[colorlinks=true,linkcolor=black,citecolor=blue!55!black,urlcolor=blue!55!black]{hyperref}
\newcommand{\doi}[1]{\href{https://doi.org/#1}{doi:#1}}
\hypersetup{pdftitle={Ensemble Learning Outperforms BioPathNet in Knowledge Graph-Based Gene Prediction for Progeroid Aging Models, Neurodegenerative, and Monogenic Metabolic Disorders},pdfauthor={Abolfazl Alipour}}
\usepackage{graphicx}

\newcolumntype{L}{>{\RaggedRight\arraybackslash}X}
\newcolumntype{R}{>{\RaggedLeft\arraybackslash}X}
\newcolumntype{C}{>{\Centering\arraybackslash}X}

\title{Ensemble Learning Outperforms BioPathNet in Knowledge Graph-Based Gene Prediction for Progeroid Aging Models, Neurodegenerative, and Monogenic Metabolic Disorders}
\author{Abolfazl Alipour\thanks{Correspondence: reza@RezaAlipour.com. ORCID: 0000-0002-9757-8823.}}
\date{December 2026}

\begin{document}
\maketitle

\begin{abstract}
\noindent Biomedical knowledge graphs rank candidate disease genes, yet random edge splits can inflate performance through memorization, gene popularity, and information leakage. Such evaluations measure profile completion rather than prediction for an unseen disease. We evaluated gene ranking under disease holdout, withholding each target disease, close relatives, and related labels from training while retaining phenotype context. The primary cohort comprised segmental progeroid aging models, neurodegenerative disorders, and monogenic metabolic disorders. We compared BioPathNet, a Neural Bellman-Ford graph neural network that uses path-based reasoning, with gene degree, personalized PageRank, their equal percentile-rank consensus, and a target-label-free ensemble combining gradient boosting, matrix factorization, and phenotype-similarity voting. The ensemble outperformed BioPathNet and recovered withheld genes near the top most strongly in most disease groups, whereas BioPathNet outperformed degree and PageRank alone but performed comparably to their consensus. In seen-disease completion, BioPathNet achieved the best average ranking, although supervision counting matched its top-ten recovery and recovery of later-reported genes remained near zero for every method. Reanalysis of published splits showed diseases described as unseen remained in training supervision in most areas, and a simple disease-similarity rule beat published BioPathNet in cardiovascular drug ranking and nearly tied it in adrenal ranking. Our results suggest that the ensemble may provide a strong first-line approach for unseen diseases, under an hour on a CPU in checked runs versus about a day of GPU training for one BioPathNet seed on the primary cohort. Results support phenotype-guided transfer first for unseen diseases, graph models for completion, and disease-level holdout with simple baselines before discovery claims.

\medskip
\noindent\textbf{Keywords:} aging; knowledge graph; graph neural network; ensemble learning; gene prediction; disease holdout; progeroid disorders; neurodegenerative disorders; monogenic metabolic disorders; BioPathNet; PageRank
\end{abstract}

\begin{figure}[!t]
\centering
\makebox[\textwidth][c]{\includegraphics[width=0.90\textwidth]{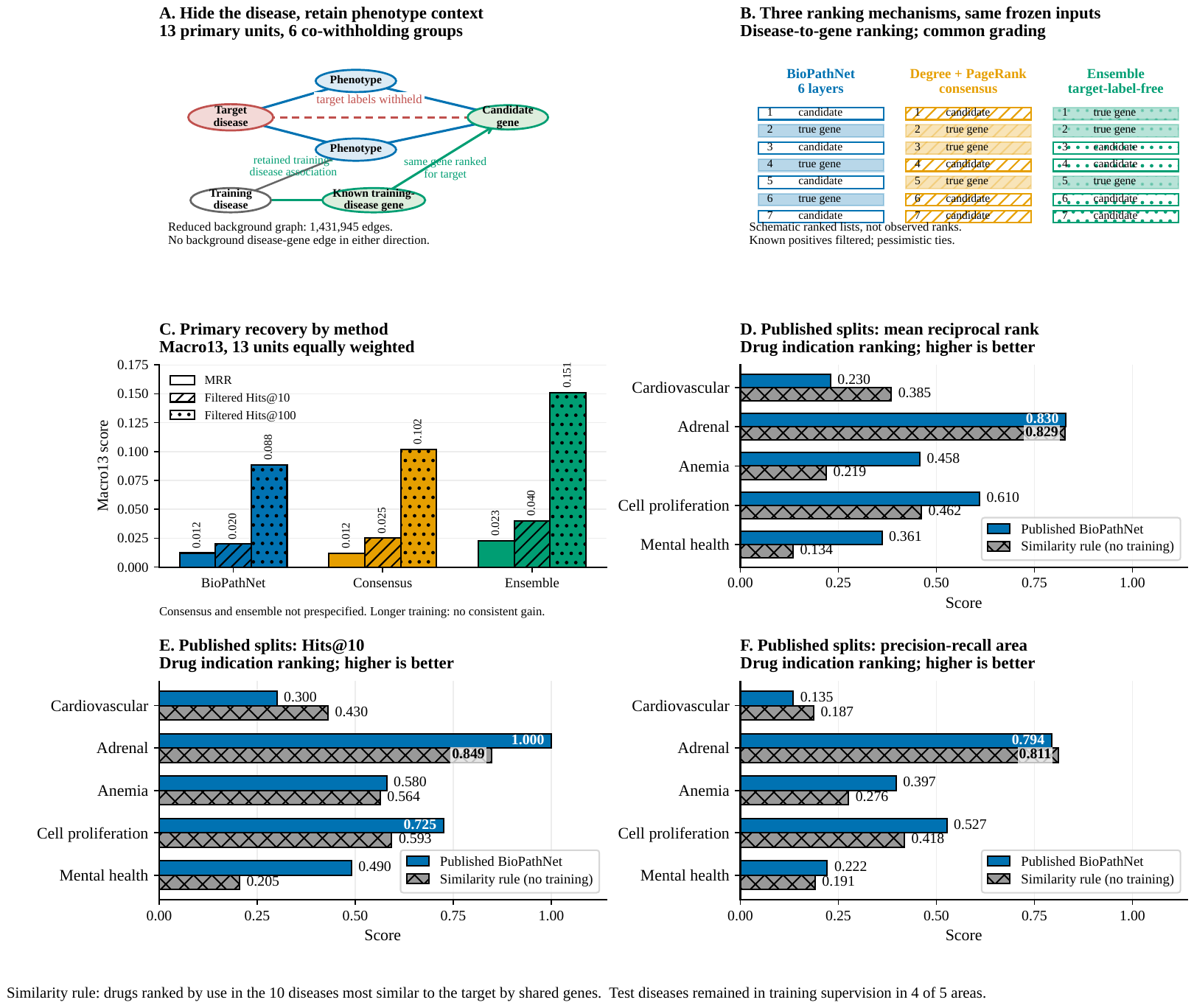}}
\caption{Consensus nearly matches BioPathNet, and the target-label-free ensemble recovers more withheld genes near the top. (A) The disease-holdout task ranked candidate genes for 13 primary disease units in 6 co-withholding groups, comprising 4 segmental progeroid aging models, 3 neurodegenerative disorders, and 6 monogenic metabolic disorders. Primary units had at least 50 withheld associations, at least 10 background context edges, and withheld associations equal to at most 5\% of the supervision gene list. Target and related known disease-gene labels were withheld, phenotype context remained, and no direct target disease-gene background edge existed. (B) BioPathNet is the six-layer graph neural network. The consensus equally averages percentile ranks from gene degree, meaning gene popularity, and personalized PageRank, meaning diffusion from the target disease. The ensemble equally averages percentile ranks from gradient boosting, matrix factorization, and phenotype-similarity voting, without using target labels. All three ranked the same candidate genes, and the ranked lists in B are schematic, not observed ranks. (C) Panel C compares mean reciprocal rank (MRR), filtered Hits at 10, and filtered Hits at 100, averaged equally over the 13 primary units (Macro13). MRR averages $1/\mathrm{rank}$ over true genes, so 1 is perfect and higher is better. Filtered Hits at 10 and 100 are the shares of true genes ranked 10 or better and 100 or better after other true target genes are removed while each gene is graded; false candidates stay and ties count against the graded gene, so these shares are not precision in one inspectable list. Consensus and ensemble were not prespecified. (D to F) The published-split reanalysis ranked drug indications, not genes, across five disease areas. Panels D, E, and F compare published BioPathNet with a no-training disease-similarity rule on MRR, Hits at 10, and precision-recall area, respectively; higher is better for all three. Here MRR averages $1/\mathrm{rank}$ over true drug indications, Hits at 10 is the share ranked 10 or better, and precision-recall area summarizes precision across recall levels. The similarity rule ranked drugs by their use in the ten diseases most similar to the target by shared genes. It exceeded BioPathNet on all three metrics in cardiovascular indication and on precision-recall area in adrenal indication, while BioPathNet retained higher values on most remaining metric and area combinations. Test diseases remained in training supervision in 4 of 5 areas.}
\label{fig:graphical-abstract}
\end{figure}

\section{Introduction}

Identifying genes that contribute to disease remains a central problem in human genetics. Experimental validation is slow and expensive, and computational methods are therefore often used to rank candidate genes and decide which hypotheses merit follow-up \cite{moreau2012,piro2012}. This ranking problem is especially difficult when recorded associations are noisy. Many recorded disease-gene associations may reflect shared pathways, correlated phenotypes, or uneven study intensity rather than causal mechanisms, and a monogenic disease can carry hundreds of recorded associations, most of which are not causal assignments. A useful prioritization method must therefore do more than recover genes that are already prominent in the literature. It should identify plausible candidates for a disease whose known gene associations are unavailable.

Network medicine provides one basis for such rankings. Diseases can share genes, disease-associated genes tend to cluster in molecular networks, and network neighborhoods can reveal disease modules and potential drug targets \cite{goh2007,barabasi2011,menche2015,guney2016}. Biomedical knowledge graphs represent these relationships explicitly by connecting genes, diseases, phenotypes, pathways, drugs, and anatomical structures \cite{himmelstein2017,chandak2023}. OptimusKG is a recent large-scale example \cite{vittor2026}. In principle, a model trained on such a graph could combine many forms of biological evidence and infer disease-gene associations that are not recorded directly.

Phenotype similarity offers a simpler and well-established route to the same task. The Human Phenotype Ontology provides a structured vocabulary for clinical features, allowing diseases with similar presentations to be compared quantitatively \cite{robinson2008hpo,kohler2009}. Phenome-wide similarity and integrated phenotype-genotype systems use that information to prioritize candidate genes \cite{hoehndorf2011,smedley2015}. Inductive matrix completion addresses the corresponding cold-start problem, defined here as ranking genes for a disease with no known gene labels in training and with phenotype context only, by learning latent disease and gene representations from observed features \cite{natarajan2014}. Matrix factorization itself is a standard latent-factor method \cite{koren2009}. The underlying idea is transfer from training diseases: genes associated with phenotypically similar diseases become candidates for the target disease. Any more complex graph model should therefore be compared with this mechanism, rather than with chance alone.

Graph diffusion provides another strong baseline. Random walks and related propagation methods spread information from known disease genes or from a target disease through the network, assigning higher scores to nearby candidates \cite{kohler2008walk,vanunu2010,cowen2017}. These methods are effective partly because biological networks contain genuine local structure. They also expose a persistent confound: highly connected and well-studied genes are easier to recover, and popularity can therefore resemble biological relevance \cite{erten2011}. Previous benchmarks have shown that conventional cross-validation may overestimate propagation performance and that simple diffusion can remain difficult to outperform in genetic-association seeding settings \cite{picartarmada2019}. Careful evaluation must also account for which information would have been available before a tested association was known \cite{bornigen2012}. Unbiased association-data-driven evaluation designs address related gold-standard bias \cite{fine2019}.

Graph neural networks extend these approaches by learning how information should move through a graph. Graph convolution, inductive neighborhood aggregation, and relation-specific message passing allow models to combine topology, node attributes, and relation types \cite{kipf2017,hamilton2017,schlichtkrull2018,li2022}. Path-based methods make a stronger claim: they learn patterns over multi-step routes between diseases, genes, phenotypes, and other named items in a graph, and can, in principle, generalize to links involving items not seen during training \cite{zhu2021}. Subgraph-reasoning methods make a related inductive claim by reasoning over local subgraphs around a candidate relation \cite{teru2020}. BioPathNet is a biomedical adaptation of the Neural Bellman-Ford Network for link prediction in knowledge graphs \cite{hu2026}. TxGNN provides a related example in drug repurposing and used disease and disease-area holdout after recognizing that random pair splits mainly measure completion among diseases already represented in training \cite{huang2024}. The relevant question is therefore not whether graph models can complete a partly observed neighborhood. It is whether learned path composition improves gene ranking when the target disease and related supervision are withheld.

That distinction is easily obscured by evaluation design. Random edge splits leave most of a disease profile in training, allowing a model to interpolate among known associations. Degree provides a second shortcut because prominent genes can rank highly without disease-specific evidence. Locus-based tests can introduce a third shortcut when a gene being evaluated was already a training positive for the same disease. Studies of knowledge graph completion have shown that simple rules, frequency baselines, split construction, and tie handling can materially change conclusions \cite{akrami2020,safavi2020,sun2020,celebi2019,alshahrani2021}. Cold-start disease-gene experiments and biomedical leakage benchmarks address related concerns \cite{zhang2025,briere2026}, as does the broader literature on information leakage in machine learning \cite{kaufman2012,kapoor2023}. A convincing discovery benchmark must therefore withhold the disease, not merely some of its edges, and must compare learned models with the strongest simple explanations available.

Here, we evaluated that standard on a reduced OptimusKG graph for three disease groups: segmental progeroid aging models, neurodegenerative disorders, and monogenic metabolic disorders. The 13 primary units comprised 4 segmental progeroid aging models, 3 neurodegenerative disorders including late-onset Parkinson disease, and 6 monogenic metabolic disorders. The aging relevance of the cohort comes from the progeroid models, which mimic parts of aging early in life, and from neurodegeneration. The monogenic metabolic units, including neonatal diabetes, are not aging diseases and are not presented as such. They test the same withheld-disease ranking problem in inherited metabolic disorders with recorded gene associations. For each disease unit, the target cluster and related known disease-gene labels (supervision) were withheld, while phenotype context and training diseases remained available. A six-layer BioPathNet configuration was compared with gene degree, personalized PageRank, their consensus, the equal average of degree and PageRank percentile ranks, and a target-label-free ensemble combining gradient boosting, matrix factorization, and phenotype-similarity voting (Figure 1). The study tested whether BioPathNet ranked withheld disease genes better than popularity and diffusion, and whether the same graph contained additional signal that a method built around phenotype-guided transfer from training diseases could recover.

In this benchmark, BioPathNet performed better than degree or PageRank alone, but its average ranking was close to their consensus and its primary gene shortlists were weaker. Longer training did not produce a consistent improvement. The ensemble recovered more withheld associations near the top in most disease groups, although performance varied by group and the ensemble was not prespecified. A matched feature-construction check showed that a pruning asymmetry in the original ensemble features did not explain that advantage. On 16 secondary units, the frozen ensemble again led on the unit-equal average, but it trailed BioPathNet when test associations or co-withholding groups weighed equally, which makes the secondary check only partial confirmation. In seen-disease completion under one common protocol, BioPathNet had the best average ranking and top-100 recovery, supervision counting tied its top-10 recovery, the ensemble trailed both, and retrospective recovery of genes first reported in 2020 or later remained near zero for every method. Calibrated training-disease-selection analyses were consistent with transferable phenotype-mediated structure in many units. Reanalysis of the published BioPathNet drug-repurposing splits further showed that test diseases remained in supervision in four of five disease areas, with a disease-similarity rule exceeding the published cardiovascular result and mixed findings elsewhere. Together, these results suggest that apparent discovery performance should be interpreted against disease-level holdout and simple graph baselines before model complexity is taken as evidence of new biological insight.

\section{Methods}

\subsection{Data and disease holdout}

The source graph was OptimusKG version 2.0, with 190,531 nodes and 21,813,816 edges \cite{vittor2026}. Disease names were harmonized with the Mondo Disease Ontology \cite{vasilevsky2026}. The supervision pool contained 191,953 recorded disease-gene associations selected by disease scope: 678 neurodegenerative, diabetes, and aging disease terms, of which 662 had supervision. The evaluated cohort had three buckets: segmental progeroid aging models, neurodegenerative disorders, and monogenic metabolic disorders. The 13 primary units comprised 4 segmental progeroid aging models, 3 neurodegenerative disorders including late-onset Parkinson disease, and 6 monogenic metabolic disorders. Neonatal diabetes belongs to the monogenic metabolic group and is not classified as an aging disease in this study. These records are associations, not validated causal genes. The labels are noisy: a monogenic disease can contribute hundreds of recorded associations, most of which are not causal assignments, and the task is therefore recovery of recorded associations rather than causal identification.

Training used a reduced background graph of 1,431,945 edges, shared across the prepared input files for the 13 primary folds. It contained phenotype-gene, gene-gene, Gene Ontology, Reactome pathway, disease-phenotype, drug-gene, drug-disease, and disease-disease edges \cite{ashburner2000,jassal2020}. About 8.8 million anatomy-gene expression edges were excluded. A central nervous system filtered anatomy subset of 1,397,674 edges was added back, expanding the background graph from 1,431,945 to 2,829,619 edges. In Parkinson disease completion, 17,290 of 17,448 candidate genes, 99.1\%, carried an anatomy edge, with a median of 41 of 48 possible anatomy heads per gene, so the added feature was near-constant across candidates. We therefore excluded anatomy from the benchmark graph: adding the tested subset nearly doubled message-passing edges and graphics processing unit training cost, but gave no measured ranking improvement in Parkinson disease completion. The full 8.8 million edge anatomy family was not tested, and other omitted source relation families were not tested either. Disease-gene edges formed the supervision pool rather than the background graph. The 21,813,816 source edges comprised 1,431,945 background edges, 191,953 supervision-pool disease-gene edges, 8,787,955 omitted anatomy-gene edges, and 11,401,963 other omitted edges. Appendix~\ref{app:edge-accounting} lists this distribution by relation label. The disease-gene source family held 9,734,774 edges, of which 9,542,821 were outside the selected disease scope and were omitted. The largest other omitted family was drug-drug edges, with 1,345,376 edges. Every result is therefore conditional on this reduced graph, which is 6.6\% of the source graph by edge count. The background graph contains no disease-to-gene edge in either direction. Every phenotype association row in it runs from a phenotype node to a gene, and no target disease has a direct background edge to any test, validation, or known positive gene (Appendix A).

\begin{figure}[htbp]
\centering
\makebox[\textwidth][c]{\includegraphics[width=0.90\textwidth]{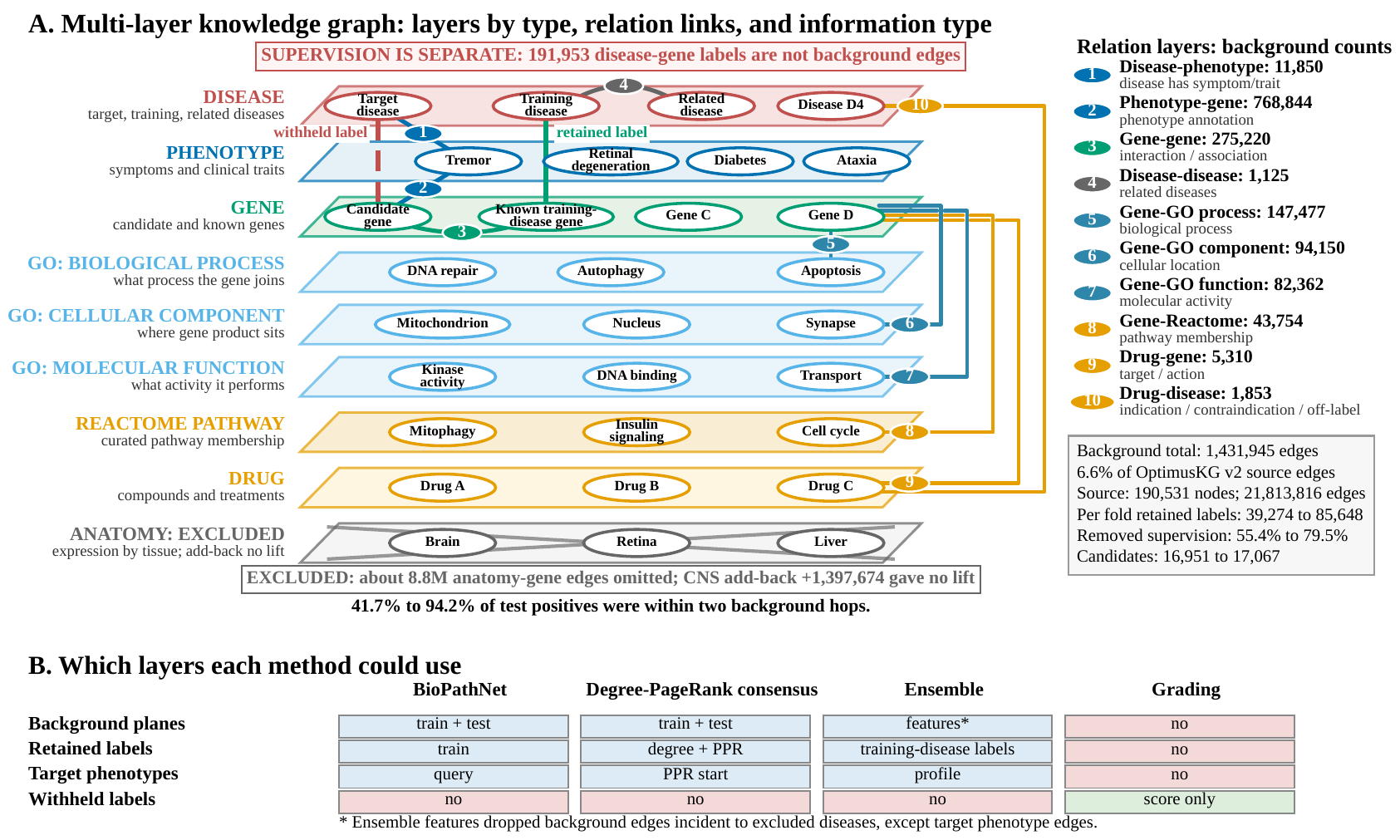}}
\caption{Background context and known disease-gene labels are separate inputs to the disease-holdout benchmark. (A) Each plane holds one type of named item in the reduced OptimusKG background graph: disease, phenotype, gene, Gene Ontology (GO) process, component, and function, Reactome pathway, and drug. Numbered edges are relation layers, and the legend gives each layer count and meaning. The background graph has 1,431,945 edges and no disease-gene edge. Known disease-gene labels, called supervision, sit outside it: green labels are retained for training diseases and the dashed red target label is withheld. The grey anatomy plane was excluded from the reduced graph; Methods gives the scoped anatomy test. (B) The matrix shows what BioPathNet, the degree plus personalized PageRank consensus, and the target-label-free ensemble could use in training, at the test query, and in grading. Degree means gene popularity, personalized PageRank means diffusion from the target disease, and the ensemble combines gradient boosting, matrix factorization, and phenotype-similarity voting. Which related diseases were withheld was chosen using held-out labels, so the split was target-label-free for scoring but not fully test-blind in cohort construction.}
\label{fig:kg-layers}
\end{figure}

Figure 2 is a multi-layer network schematic, organized plane by plane: diseases connect to phenotypes, phenotypes connect to genes, and genes connect sideways to other genes and downward to process, location, function, pathway, and drug layers. Disease-gene labels sit outside the background planes, separating retained training-disease labels and withheld target labels from background context. Figure 2 also shows which layers each method could use. Figure 3 shows withholding and grading. The evaluation set contained 29 disease units: 13 primary and 16 secondary. Primary units had at least 50 withheld associations, at least 10 background-graph context edges, and withheld associations equal to at most 5\% of the supervision gene list. That 5\% cap is a scope limit, not a biological claim. It excluded common late-life diseases with very large recorded gene lists from the primary cohort, so the primary results do not describe ranking for those diseases. Secondary units had 20 to 49 withheld associations, fewer than 10 context edges, or both. Secondary results are descriptive. The main ensemble analysis covered the 13 primary units, and a frozen version of the same ensemble, with no setting changed, was also run on the 16 secondary units as a check. For each unit, training supervision excluded the target disease, its cluster mates, ontology ancestors, and related diseases selected by a gene-overlap rule: overlap coefficient at least 0.3 and at least 20 shared genes, plus two named Parkinson-related diseases removed by explicit rules. The overlap rule used held-out labels to decide what else to withhold. This selection used held-out information and would not be available in the same form for a truly unseen disease. A primary fold is one held-out primary disease-unit experiment. The denominator for removal percentages is the full supervision pool of 191,953 disease-gene labels. In each primary fold, withholding the target, cluster mates, ontology ancestors, and overlap-selected related diseases removed 55.4\% to 79.5\% of that pool, leaving 39,274 to 85,648 retained training labels, or 20.5\% to 44.6\% of the pool. The smallest and largest retained-label values came from different folds, so they are not paired values from one fold. Removal was large because broad ontology ancestors and related diseases carry very large disease-gene label sets; deleting those diseases deletes many labels at once, not only the target disease labels. Primary test sets ranged from 52 to 730 associations, 3,303 test associations in total. Held-out associations were split into validation and test sets before the reported runs. Each unit was graded only on its own withheld associations. Supplementary Table~\ref{tab:supp-clusters} lists 30 withheld cluster members. Twenty-nine were evaluated units. Alzheimer disease 18 was a withheld mate only and was not evaluated. The 13 primary units fall into six co-withholding groups, so units within a group are not independent.

Withholding removed direct disease-gene labels. It did not remove indirect graph paths. The target disease kept phenotype edges, and phenotypes kept gene edges. Between 41.7\% and 94.2\% of primary test positives were within two background-graph hops of the target disease. Related diseases with gene-set overlap coefficient from 0.15 to below 0.30 with the target were retained in supervision by design. These similar retained diseases are called the disclosed band below. The test therefore asks whether learned transfer adds ranking information beyond popularity and diffusion on a graph where short indirect paths and moderately related diseases remain.

\begin{figure}[htbp]
\centering
\makebox[\textwidth][c]{\includegraphics[width=0.90\textwidth]{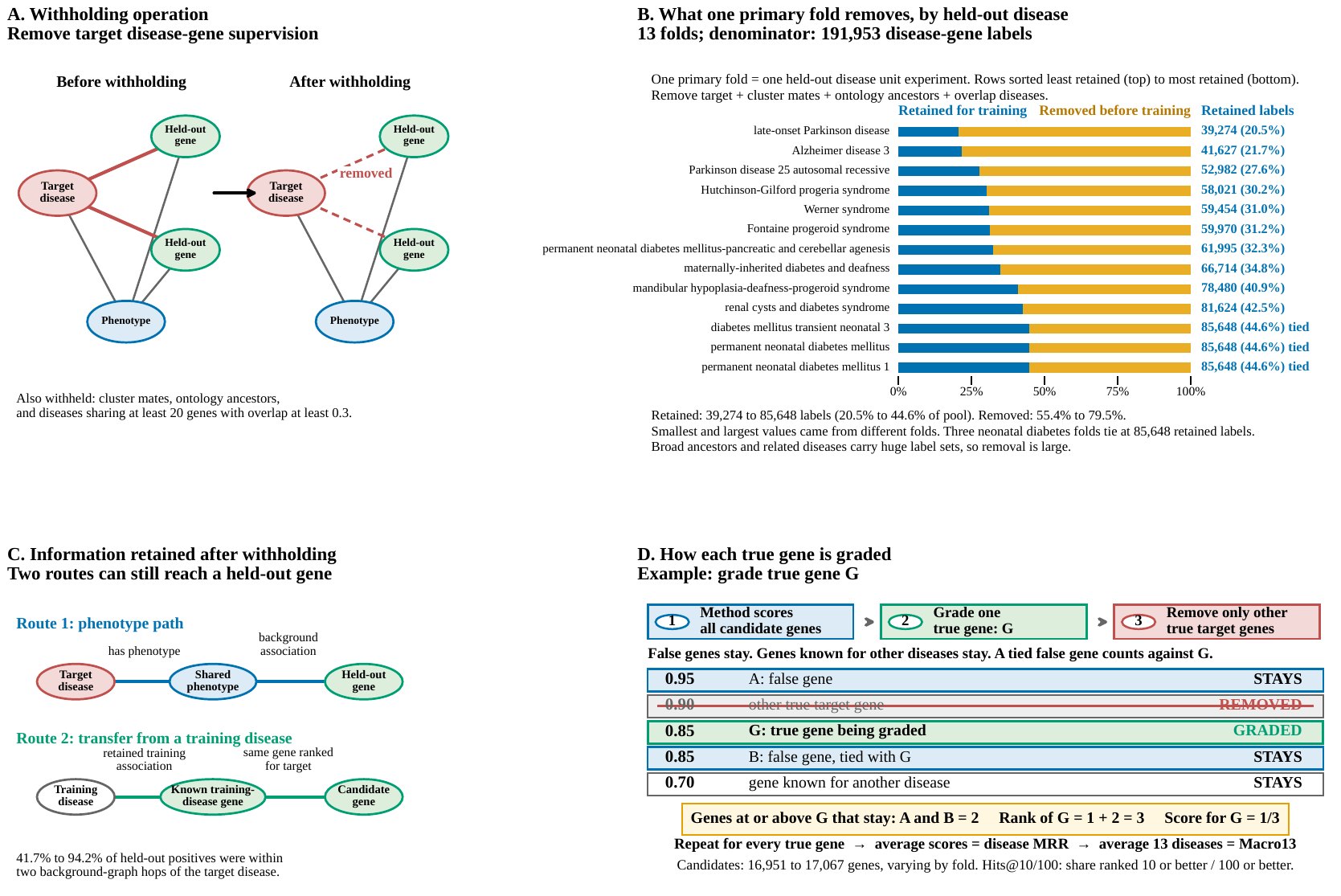}}
\caption{Withholding removes most labels, and each true gene is graded on its own. (A) Withholding removed target, cluster-mate, ancestor, and high-overlap disease-gene labels from training; phenotype links remained, so the task was ranking genes for a disease with no retained target gene labels. (B) Each bar is one primary fold, meaning one held-out primary disease-unit experiment. The full pool of 191,953 disease-gene labels is split into retained training labels (blue) and removed labels (orange), sorted from least to most retained. The number and percentage in parentheses after each disease name are the retained label count and its share of the 191,953-label pool. (C) Held-out genes stayed reachable through a target to phenotype to gene path and through transfer from training diseases. (D) The example grades one true gene G. Other true target genes are removed, all other candidates stay, and ties count against G. Here A and B stay at or above G, so G ranks 3 and scores $1/3$. Disease mean reciprocal rank (MRR) averages $1/\mathrm{rank}$ over its test genes, so 1 is perfect and higher is better; Macro13 averages the 13 disease MRR values equally. Filtered Hits at 10 and 100 are the shares of test genes ranked 10 or better and 100 or better after this removal, not precision in one inspectable list.}
\label{fig:benchmark-flow}
\end{figure}

\subsection{Model, simple rules, and grading}

The graph model was a BioPathNet configuration \cite{hu2026}, based on the Neural Bellman-Ford Network \cite{zhu2021}. BioPathNet is a named biomedical adaptation of that architecture, not a generic graph neural network family. The configuration used six layers, hidden dimension 32, DistMult messages \cite{yang2015}, principal neighbourhood aggregation \cite{corso2020}, and binary cross-entropy loss. Training used Adam optimization \cite{kingma2015} with learning rate $10^{-3}$, a batch size of 32, type-aware strict negative sampling with adversarial temperature 1, 64 negatives per positive, and one epoch, meaning one full pass over each unit training supervision. Weight decay is not specified in the released config, so no weight decay value is stated here. Primary units used three seeds. Secondary units used one seed. The main configuration used one pass because longer training did not improve performance in the settings tested. In a four-epoch Parkinson completion run, epoch 1 had the best validation mean reciprocal rank, 0.0195, versus 0.0158 at epoch 2, 0.0168 at epoch 3, and 0.01664 at epoch 4, while training loss fell from 0.0036 to 0.0012. A second disease-held-out pass on three probe diseases was mixed: Werner syndrome was flat on test mean reciprocal rank, 0.00346 to 0.00347; Hutchinson-Gilford progeria improved; renal cysts and diabetes worsened on test and improved on validation. The three probe diseases also selected whether disease-phenotype edges were retained, and the probes remained in the primary roster.

Figure 4 contrasts the mechanisms. Degree scored each gene by its total number of incident edges in the background graph plus training supervision, counting repeated edges. Personalized PageRank \cite{page1999} used the same background plus training-supervision graph, treated edges as undirected, summed duplicate edges, used symmetric normalization, spread score from the target disease with restart probability 0.5, and ran at most 100 iterations with tolerance $10^{-6}$. The consensus score was prospectively computable: convert degree and PageRank to percentile ranks within the candidate genes, give tied scores average ranks, and average the two percentiles equally. The equal-weight consensus was not prespecified, and no independent confirmation set was available. A per-unit oracle comparator, defined as the better of degree and PageRank for each unit, is reported only as a sensitivity analysis because it cannot be applied to a new disease before grading. Reciprocal rank fusion with constant 60 was evaluated as a second fixed consensus.

All disease-held-out arms were graded under one common protocol, meaning the same candidates, filter, tie rule, and metrics for every method. Ranking direction was disease to gene only. Withholding means removing disease-gene labels from the training input, not deleting genes. For each fold, the prepared input files contained the background links, retained training labels, validation labels, and test labels. The input file list contained every disease, phenotype, gene, pathway, drug, and Gene Ontology term named in those four places. Candidate genes were the genes in that list: 16,951 to 17,067 per primary unit and up to 17,205 in secondary units. Background links were identical across primary folds, but retained, validation, and test labels differed, so input lists and candidate counts differed. A gene named in none of those four places was absent and could not be ranked in that fold. Candidate count was therefore a fold property, not a method choice. Each method scored every candidate once. Test genes were then graded one at a time. The known positives in this filter are the target disease own validation and test genes, because retained target training supervision was zero. While grading one true target test gene, all other true target validation and test genes were removed from its competitors. Every other candidate remained, including false candidates and genes known for other diseases. Ties were pessimistic: rank equaled one plus the number of remaining competitors scoring at least as high as the graded gene. Reciprocal rank was computed separately for each test gene and averaged within each disease to give that disease mean reciprocal rank. Macro13 then averaged the 13 disease mean reciprocal ranks equally, regardless of test-set size. Example: ranks 3 and 1 in one disease give $(1/3+1)/2=0.667$ for that disease. Hits at 10 and Hits at 100 were the shares of test genes with filtered rank at most 10 and at most 100. Filtered therefore means other true target genes were removed during each gene grading, so these values are recovery shares, not raw precision in an inspectable top list. Headline values are macro-averages across the 13 primary units unless stated otherwise. Micro values average over all 3,303 primary test associations, so large units weigh more. Six-group values average the six co-withholding group means, so each group weighs one sixth. Familial Alzheimer and maturity-onset diabetes each contain one primary unit, so each single unit carries one sixth of that aggregate. Macro13 means the macro-average over 13 primary units. For primary BioPathNet values, seeds were averaged within each unit first, then units were averaged equally. Exact Wilcoxon signed-rank tests \cite{wilcoxon1945} are reported only as naive unit-level tests because units within a co-withheld set are dependent.

\begin{figure}[htbp]
\centering
\makebox[\textwidth][c]{\includegraphics[width=0.90\textwidth]{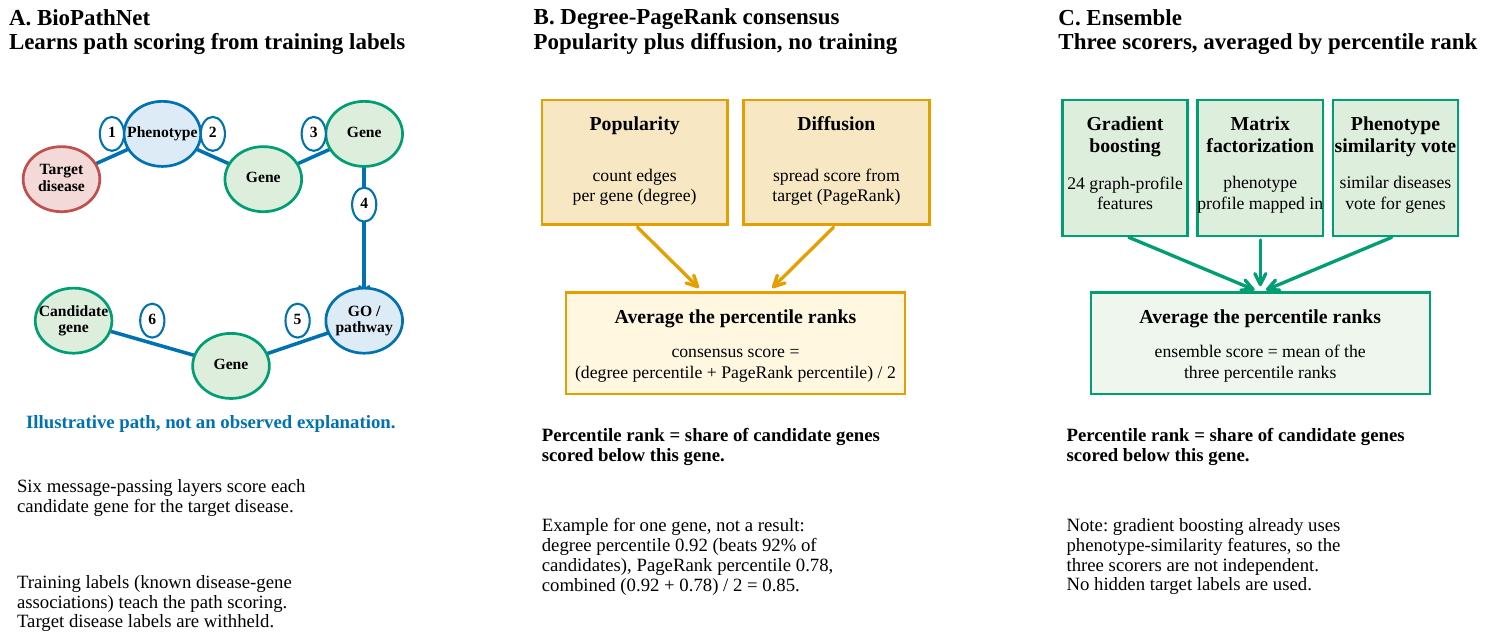}}
\caption{The figure shows three ways to rank candidate genes for a withheld disease, using the same retained training labels and phenotype context. (A) BioPathNet, the six-layer graph neural network, learns path scoring from retained training labels; the numbered path is illustrative, not an observed explanation, and it ends at a candidate gene. (B) The consensus needs no training: it equally averages the percentile ranks of gene degree, meaning gene popularity, and personalized PageRank, meaning diffusion from the target disease. (C) The target-label-free ensemble equally averages percentile ranks from gradient boosting, matrix factorization, and phenotype-similarity voting. Gradient boosting already uses phenotype-similarity features, so the three ensemble scorers are not independent. Percentile rank means the share of candidate genes scored below a gene, so higher is better. The arithmetic example in B is for one gene and is not a result. Consensus and ensemble were not prespecified.}
\label{fig:model-comparison}
\end{figure}

\subsection{Target-label-free ensemble analysis}

To test whether the benchmark data contained additional extractable signal, a target-label-free ensemble analysis used the prepared input files for each primary fold: the shared background graph, retained training supervision, and saved candidate gene lists. Training diseases were diseases whose disease-gene associations remained in retained supervision after withholding; eligible training diseases were the distinct sources in that retained supervision, 547 to 637 per unit. Their overlap with the target, cluster mates, withheld ancestors, and overlap-withheld diseases was zero in every unit, and target supervision rows in training were zero. Disclosed-band diseases stayed eligible because the benchmark design retained them. Feature construction was not identical across arms in the original ensemble run. BioPathNet and PageRank retained background edges incident to withheld cluster mates and excluded diseases. Ensemble feature construction dropped background edges incident to excluded diseases, except target phenotype edges. To test that asymmetry, the ensemble was rerun on the 13 primary units with unpruned feature construction, meaning feature construction read the full 1,431,945-edge background graph that BioPathNet and PageRank read, with the same supervision, candidates, grading, hyperparameters, and five seeds. The frozen ensemble was also applied unchanged to the 16 secondary units, with no setting, feature, or weight changed. Both checks are reported in Results.

The ensemble is the equal average of percentile ranks of three components. First, gradient boosting, implemented with the scikit-learn histogram gradient boosting classifier \cite{friedman2001,pedregosa2011}, classified disease-gene pairs from 24 graph-profile features: gene degree and annotation counts, phenotype overlap and diffusion features between the query disease and each gene, and training-disease-transfer features such as phenotype-similarity votes and pathway transfer scores. Training positives were capped at 300 sampled associations per disease, with five uniform negatives per positive drawn from candidate genes that were not positives for that disease. The classifier used log loss, 300 iterations, learning rate 0.06, at most 31 leaf nodes, minimum leaf size 40, $L_2$ regularization 1.0, and feature fraction 0.9, with no early stopping. Second, phenotype-mapped matrix factorization \cite{koren2009,natarajan2014} took a rank-64 truncated singular value decomposition of the term-frequency inverse-document-frequency weighted training-disease-by-gene matrix, then mapped a query disease phenotype profile to a latent disease factor by kernel ridge regression with regularization 1.0. The target disease entered only through its retained phenotype profile. Third, phenotype-similarity voting scored each gene by inverse-document-frequency weighted phenotype cosine similarity between the target and eligible training diseases containing the gene. Gradient boosting features already include phenotype-similarity voting features, so the three components are not independent methods.

The ensemble is target-label-free, not fully test-blind. Test and validation labels were used only for the target-gene grading filter, final grading, and clearly labelled diagnostics. They were not used for features, training, training-disease selection, ensemble weights, or tuning in the ensemble arm. Which diseases were withheld was chosen using held-out labels, because the withholding lists were built from overlap with the held-out disease-gene labels. The supported wording is no additional target-label use, conditional on that curation. Hyperparameters were fixed constants in code, but their predeclaration timing is unverifiable from artifacts, and the ensemble combination was not prespecified. Nested disease-level validation was not performed for the ensemble, and no nested estimate is therefore reported. Five paired seeds were run. Paired means the same seed and the same sampled training rows for every shared training disease in every arm, so arm differences cannot come from a different random draw. Seed means and seed standard deviations are reported. Plus or minus values are one sample standard deviation over five seeds. They measure seed noise only, not unit sampling uncertainty or a confidence interval. The 13 units and six groups are fixed.

Two ablations bound simple explanations. Band removal deleted disclosed-band diseases from training, training diseases, and background features. Phenotype-edge removal deleted all 768,844 phenotype-to-gene edges before feature construction, while retaining disease phenotype profiles, which are a different edge type. A target-agnostic gradient boosting control used only gene popularity and annotation-count features, so it returned the same ranking for every target disease.

\subsection{Calibrated training-disease-selection benchmark}

A separate benchmark asked whether eligible training-disease gene sets contain target-specific structure at all. In this test-label-selected training-disease benchmark, a score is a nonnegative weighted sum of eligible training-disease gene sets, each training disease scaled by the square root of its gene-set size. Training diseases and weights were chosen greedily to maximize test mean reciprocal rank, then refined by coordinate ascent. Test labels select and weight training diseases in this arm by design. The result is not deployable, not an upper bound, and not a universal ceiling. Greedy search plus refinement is a lower bound on the best score in this stated family, for true and random sets alike.

Because answer-guided search overfits even random gene sets, the identical pipeline was repeated from scratch on 1,000 matched random gene sets per unit. Rich matching held fixed set size and matched degree band, graph distance to the target, and supervision degree, meaning the number of eligible training-disease gene sets containing the gene. For a random set, the filter was target validation genes plus the random set, so competitor counts matched true grading. The interpretable quantity is the excess of the true value over its matched-random level, never the true level alone. Percentiles are per unit, with no multiplicity adjustment across 13 units and no dependence adjustment across the six groups. Counts at or above the 95th percentile are descriptive, not family-wise claims. Appendix B gives the full calibration, a second training-disease family, controls, and training-disease selection summaries.

\subsection{Supporting checks}

Label shuffles tested whether training supervision drove model predictions. Disease-gene labels were shuffled across diseases and within diseases on three probe diseases: Werner syndrome, Hutchinson-Gilford progeria syndrome, and renal cysts and diabetes syndrome. Each shuffle preserved one degree margin, not both. Locus grading split known genes into trained-on and withheld panels, masked trained-on genes, and restricted the headline withheld panel to loci covered by Open Targets locus-to-gene, abbreviated L2G \cite{mountjoy2021,ghoussaini2021,ochoa2021}.

Seen-disease completion and a retrospective temporal check tested the seen-disease setting, where most of a disease profile remained available, under one common protocol for every method (Figure~\ref{fig:temporal-completion}, Supplementary Table~\ref{tab:temporal-completion}). Completion hid 5\% of Parkinson disease associations ($n=339$ hidden) and Alzheimer disease associations ($n=621$ hidden) while retaining the remaining target profile. BioPathNet, degree, personalized PageRank, their equal percentile-rank consensus, supervision counting, and the ensemble were graded on the same 17,448 fixed candidate genes, the same hidden associations, and the same retained-positive filter, with disease-to-gene ranking and pessimistic ties. Retained training and validation positives were filtered identically, leaving 11,203 ranked candidates for Parkinson disease and 5,655 for Alzheimer disease. Other hidden test positives remained competitors, so each ranked list is an inspectable list rather than a list with all known positives removed. BioPathNet scores were saved epoch-1 completion score vectors from the six-layer, width-32 configuration trained with a rank-loss objective and seed 1337; that objective differs from the binary cross-entropy objective used under disease holdout. Degree and personalized PageRank used the background graph plus retained supervision, with duplicate edges summed, undirected symmetric normalization, and PageRank restart probability 0.5. Supervision counting scored a candidate gene by summing, over other diseases containing that gene, the overlap between that disease gene set and the retained target gene set. The ensemble kept the same three components and equal percentile-rank average, averaged over five sampling seeds. Gradient boosting and matrix factorization were trained on other diseases only, phenotype-similarity voting excluded the target itself, and hidden associations were excluded from ensemble training, features, phenotype-similarity voting, weights, and tuning. The retained target profile entered counting and ensemble feature construction through retained supervision, and the target phenotype profile entered ensemble query features, as expected in a seen-disease setting.

The retrospective temporal check graded fixed-list genes first reported in the GWAS Catalog, meaning the genome-wide association study catalog, in 2020 or later and absent from retained training and validation positives: 29 Parkinson disease genes and 239 Alzheimer disease genes. The checkpoint, supervision, and background graph were modern and contained post-2020 information outside the clean query sets. That leakage favors graph methods, and the temporal check is therefore descriptive rather than a prospective estimate. It asks whether any method placed later-reported genes near the top of an inspectable ranked list despite modern information elsewhere in the graph.

\section{Results}

\subsection{The consensus matches BioPathNet on average and beats its primary filtered shortlists}

BioPathNet had higher mean reciprocal rank than either simple rule alone. Across 13 primary diseases, BioPathNet mean reciprocal rank was 0.012229. Degree scored 0.003737 and PageRank scored 0.006650. BioPathNet beat each rule in 11 of 13 units. Naive exact Wilcoxon $p$ values were 0.006 against degree and 0.005 against PageRank. Units are dependent within co-withheld sets, so these values are descriptive only.

That advantage disappeared against the consensus. Consensus mean reciprocal rank was 0.012066. The BioPathNet mean lead was only 0.000163, and BioPathNet won only 4 of 13 diseases. The naive exact Wilcoxon $p$ value was 0.635. The median paired difference favored consensus. More important for gene discovery, the consensus produced better filtered shortlists. The model beat consensus on Hits at 10 in 4 of 13 units and on Hits at 100 in 3 of 13 units. Hits at 10 was 0.025059 for consensus and 0.019993 for BioPathNet. Hits at 100 was 0.102006 for consensus and 0.088397 for the model (Table~\ref{tab:main}).

\begin{figure}[htbp]
\centering
\includegraphics[width=0.90\textwidth]{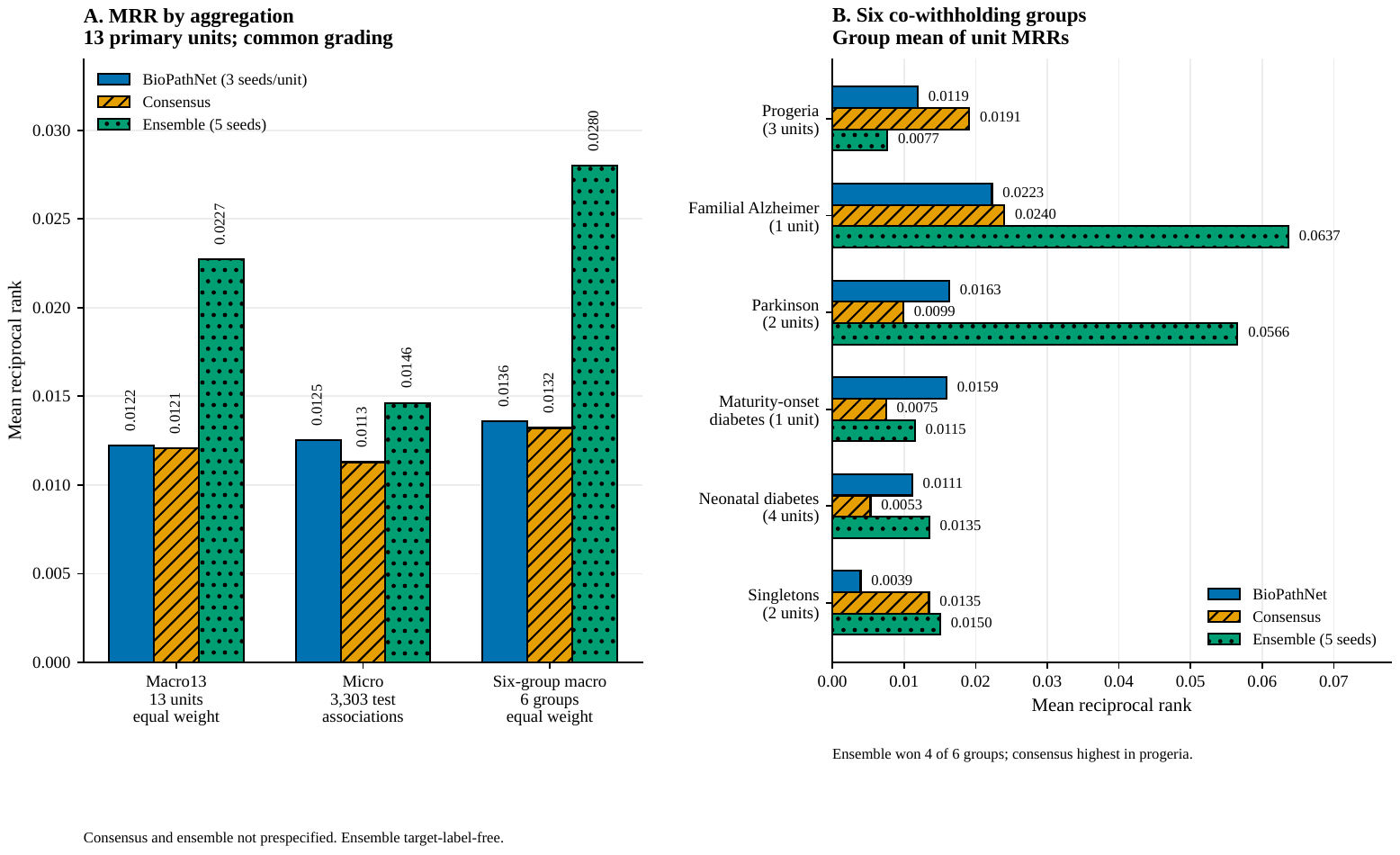}
\caption{The ensemble lead is largest when disease groups weigh equally and smallest when test associations weigh equally. The task is disease-holdout gene ranking on the 13 primary units, comparing BioPathNet, the degree plus personalized PageRank consensus, and the target-label-free ensemble under the same candidates and grading. (A) The panel shows mean reciprocal rank (MRR), the average of $1/\mathrm{rank}$ over true genes, under three aggregations: Macro13 weights the 13 disease units equally, micro weights all 3,303 test associations equally, and six-group macro weights the 6 co-withholding groups equally; higher is better. (B) The panel shows MRR within each co-withholding group, averaged over the units in that group. The number in parentheses after each group name is the number of primary units in the group. The ensemble won 4 of 6 groups and lost progeria and maturity-onset diabetes; consensus was highest in progeria. BioPathNet averages three random seeds per unit, ensemble values are five-seed means, and consensus is deterministic. Consensus and ensemble were not prespecified.}
\label{fig:summary}
\end{figure}

Sensitivity analyses did not establish a robust mean reciprocal rank advantage over the fixed consensus (Figure~\ref{fig:summary}; Supplementary Table~\ref{tab:supp-per-unit}). With seed 1337 alone, primary BioPathNet mean reciprocal rank was 0.01193, below consensus at 0.01207, with 4 wins in 13 units. Excluding the three configuration-selection probes, BioPathNet mean reciprocal rank was 0.01163 against 0.01134 for consensus, while filtered Hits at 10 was 0.0196 against 0.0250 and Hits at 100 was 0.0862 against 0.0973. In the six co-withholding-group sensitivity, BioPathNet mean reciprocal rank was 0.013585 against 0.013216 for consensus, with 3 wins in 6 groups, while filtered Hits at 10 was 0.0239 against 0.0321 and Hits at 100 was 0.1109 against 0.1187. Micro mean reciprocal rank was 0.012526 for BioPathNet and 0.011287 for consensus. The mean reciprocal rank ordering therefore depends on grouping and weighting. The primary filtered shortlist ordering did not. Reciprocal rank fusion scored primary mean reciprocal rank 0.00960, Hits at 10 0.0187, and Hits at 100 0.0890. The original test-selected per-unit best rule scored 0.00861. It was weaker than the prospectively computable consensus because picking the better single rule after grading does not combine the information in both rankings.

Secondary diseases showed no consistent shortlist advantage. BioPathNet mean reciprocal rank was 0.01598 against 0.01287 for consensus, but wins split 8 of 16 and naive exact Wilcoxon $p$ was 0.940. Consensus led Hits at 10, 0.0278 against 0.0250. BioPathNet led Hits at 100, 0.1257 against 0.1150. The frozen ensemble check on these secondary units is reported with the ensemble results below.

\begin{table}[htbp]
\centering
\footnotesize
\caption{BioPathNet beats degree and PageRank alone, nearly ties their consensus, and trails the target-label-free ensemble on 13 primary disease-holdout units. Primary units had at least 50 withheld associations, at least 10 background context edges, and withheld associations equal to at most 5\% of the supervision gene list. Degree means gene popularity, personalized PageRank means diffusion from the target disease, consensus equally averages their percentile ranks, and the ensemble equally averages percentile ranks from gradient boosting, matrix factorization, and phenotype-similarity voting. All methods ranked the same candidates in each fold under one grading protocol. Mean reciprocal rank (MRR) averages $1/\mathrm{rank}$ over true genes within each disease and then averages the 13 diseases equally, so 1 is perfect and higher is better. Filtered Hits at 10 and 100 are the shares of true genes ranked 10 or better and 100 or better after other true target genes are removed while each gene is graded; false candidates stay and ties count against the graded gene, so these shares are not precision in one inspectable list. Values are unit-equal means. BioPathNet averages three random seeds per unit. Gradient boosting, matrix factorization, and ensemble show the five-seed mean $\pm$ seed standard deviation (SD), where the number after $\pm$ measures variation across seeds, not a confidence interval. Degree, PageRank, consensus, and the phenotype-similarity vote are deterministic and therefore have no $\pm$ SD term. Consensus and ensemble were not prespecified. Bold marks the highest mean in each metric column, with bold on the mean only when an SD is shown.}
\label{tab:main}
\begin{tabularx}{\textwidth}{@{}L r r r@{}}
\toprule
\textbf{Method} & \shortstack[r]{\textbf{Mean reciprocal rank}\\\textbf{mean $\pm$ SD}} & \shortstack[r]{\textbf{Hits at 10}\\\textbf{mean $\pm$ SD}} & \shortstack[r]{\textbf{Hits at 100}\\\textbf{mean $\pm$ SD}} \\
\midrule
BioPathNet & 0.012229 & 0.019993 & 0.088397 \\
Degree & 0.003737 & 0.007897 & 0.057360 \\
Personalized PageRank & 0.006650 & 0.014109 & 0.078269 \\
Consensus & 0.012066 & 0.025059 & 0.102006 \\
\midrule
Gradient boosting & $0.017557 \pm 0.001946$ & $0.030405 \pm 0.003458$ & $0.142141 \pm 0.007719$ \\
Matrix factorization & $0.015929 \pm 0.000668$ & $0.037668 \pm 0.001898$ & $0.144303 \pm 0.003852$ \\
Phenotype-similarity vote & 0.015552 & 0.026208 & 0.083547 \\
Ensemble & $\mathbf{0.022720}\pm0.001873$ & $\mathbf{0.040119}\pm0.003934$ & $\mathbf{0.150932}\pm0.005016$ \\
\bottomrule
\end{tabularx}
\end{table}

\subsection{The ensemble recovers additional top-rank signal}

The ensemble extracted substantially more macro-averaged top-rank signal from the benchmark data. The original feature construction had a pruning asymmetry, stated in Methods, and the matched unpruned check below shows that the asymmetry does not explain the advantage. Five-seed macro mean reciprocal rank was $0.022720 \pm 0.001873$, against 0.012229 for BioPathNet and 0.012066 for consensus. Filtered Hits at 10 was $0.040119 \pm 0.003934$ and Hits at 100 was $0.150932 \pm 0.005016$ (Table~\ref{tab:main}). The ensemble beat BioPathNet on macro and micro mean reciprocal rank in every seed. Micro mean reciprocal rank was $0.014626 \pm 0.000322$ for the ensemble and 0.012526 for BioPathNet. Six-group macro mean reciprocal rank was $0.027989 \pm 0.002814$ for the ensemble and 0.013585 for BioPathNet. The macro advantage is therefore larger than the micro advantage: 85.8\% on macro, 106.0\% on six-group macro, and 16.8\% on micro. Signal is concentrated in smaller units and in some disease groups, not spread evenly over test associations. Ensemble micro Hits at 100 was $0.090524 \pm 0.002441$, below consensus micro Hits at 100 at 0.093854, so shortlist superiority must name its aggregation.

Group results were mixed (Figure~\ref{fig:summary}). On seed-mean unit values, the ensemble beat BioPathNet in 9 of 13 units and in 4 of 6 co-withholding groups. It lost in progeria, ensemble $0.007666 \pm 0.000616$ against BioPathNet 0.011905 and consensus 0.019109, and in maturity-onset diabetes, ensemble $0.011498 \pm 0.000875$ against BioPathNet 0.015922 and consensus 0.007490. It won in familial Alzheimer ($0.063673 \pm 0.011397$ against BioPathNet 0.022284), Parkinson ($0.056563 \pm 0.010515$ against BioPathNet 0.016319), neonatal diabetes ($0.013497 \pm 0.000371$ against BioPathNet 0.011133), and singletons ($0.015040 \pm 0.001304$ against BioPathNet 0.003945). The two losing groups contain the three configuration-selection probe diseases, Werner syndrome, Hutchinson-Gilford progeria syndrome, and renal cysts and diabetes syndrome. Those probes are three of the four units where BioPathNet beat the ensemble. Excluding all three probes, ensemble macro mean reciprocal rank over the remaining 10 units was $0.027004 \pm 0.002478$ against BioPathNet 0.011633, with ensemble wins in 9 of 10 units. Concentration was high. Three small units with 252 of 3,303 test associations supplied 89.4\% of the macro gain. Familial Alzheimer and Parkinson groups supplied 94.5\% of the six-group gain.

\begin{figure}[htbp]
\centering
\includegraphics[width=0.90\textwidth]{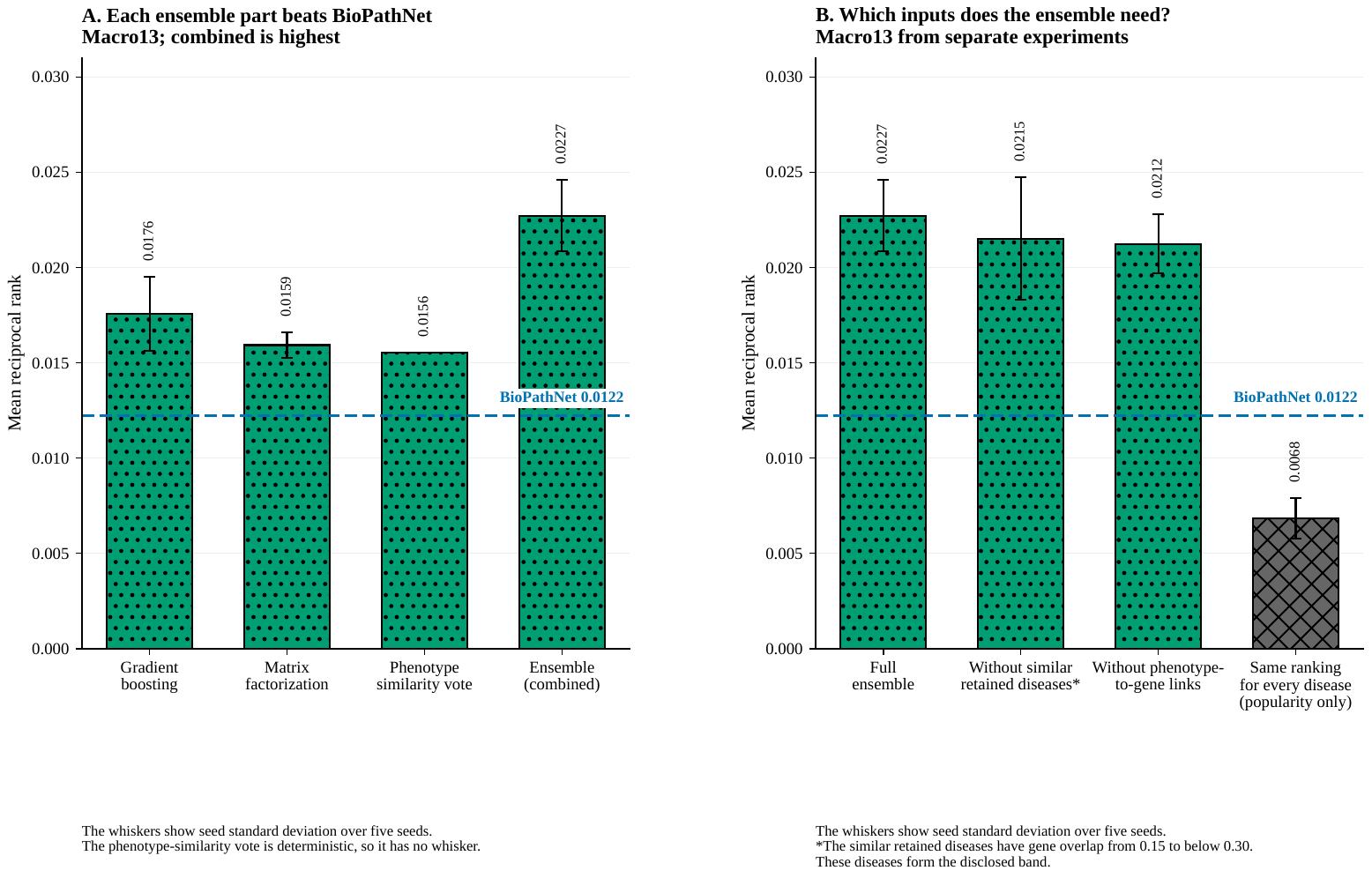}
\caption{Each ensemble part beats BioPathNet on Macro13, the combination is highest, and popularity alone does not explain it. The task is disease-holdout gene ranking on the 13 primary units. Macro13 mean reciprocal rank (MRR) averages $1/\mathrm{rank}$ over true genes within each disease and then weights the 13 diseases equally, so higher is better; the dashed line is BioPathNet at 0.012229. (A) Gradient boosting, matrix factorization, and phenotype-similarity voting each exceed BioPathNet on Macro13, but each part alone trails BioPathNet on micro MRR, which weights all 3,303 test associations equally; only the combined ensemble exceeds BioPathNet on micro MRR. (B) The bars show separate experiments, and the experiments are not cumulative. Each removal experiment starts again from the full ensemble and changes only one input, so the removals are not stacked on top of each other. In one experiment, similar retained diseases with gene overlap from 0.15 to below 0.30, the disclosed band, were removed. In a separate experiment, phenotype-to-gene links were removed. The ensemble remained above BioPathNet in both experiments. Disease phenotype profiles stayed in the phenotype-to-gene-link experiment. Matrix factorization and voting do not read phenotype-to-gene links, so those two scorers were unchanged by construction, while gradient boosting alone fell to 0.011860. The last bar is different from the removal experiments. It shows a target-agnostic gradient boosting control that uses only gene popularity and annotation counts and receives no disease-specific input, so it returns the same gene ranking for every disease. It scored 0.006842, which tests whether generic well-studied genes explain the ensemble result. The last bar is not an ensemble ablation because it does not start from the ensemble and remove one ensemble input. Whiskers show seed standard deviation (SD) over five random seeds, meaning variation across seeds rather than a confidence interval; the phenotype-similarity vote in A is deterministic and has no whisker.}
\label{fig:ensemble-components}
\end{figure}

Component results describe the form of the advantage (Figure~\ref{fig:ensemble-components}A). Gradient boosting, matrix factorization, and phenotype-similarity voting each scored above BioPathNet on macro mean reciprocal rank, but each was below BioPathNet on micro mean reciprocal rank in every seed. The ensemble was above BioPathNet on micro in every seed, so the micro advantage is a combination effect. Macro mean rank remained worse for the ensemble, about $3{,}863.4 \pm 30.8$, than for BioPathNet at 3,753.8 and consensus at 3,552.9, in every seed. Micro and six-group mean rank showed the same ordering. The advantage is top-rank recovery, not whole-list ranking. A target-agnostic gradient boosting control scored macro mean reciprocal rank $0.006842 \pm 0.001073$, well below BioPathNet and consensus. Generic gene popularity and annotation richness alone do not explain the ensemble result.

Two ablations qualify the reading (Figure~\ref{fig:ensemble-components}B). Removing disclosed-band diseases lowered seed-mean ensemble macro mean reciprocal rank by $0.001201 \pm 0.001529$ in paired seeds, about 5.3\%, to $0.021519 \pm 0.003228$, with the drop in 4 of 5 seeds. The band-removed ensemble remained above BioPathNet on macro, micro, and six-group values in every seed. Band removal also cut the ensemble micro lead over BioPathNet by 57.2\%, from 0.002100 to 0.000899, and lowered macro Hits at 100 by 9.4\% in all five seeds. The supported wording is partial band dependence, not band-driven and not band-independent. Removing all 768,844 phenotype-to-gene edges left ensemble macro mean reciprocal rank at $0.021238 \pm 0.001556$, while ensemble micro seed mean rose slightly to $0.014904 \pm 0.000615$. Gradient boosting alone fell to seed-mean $0.011860 \pm 0.000999$, below BioPathNet on seed-mean macro and on micro in every seed, although it stayed above BioPathNet macro in 3 of 5 seeds. About one third of gradient boosting macro performance depended on those edges. Matrix factorization and phenotype-similarity voting do not read phenotype-to-gene edges, so their values were unchanged by construction. The ensemble advantage does not depend only on phenotype-to-gene edges. The gradient boosting advantage does. This ablation cannot tell whether that share is legitimate background knowledge or a provenance shortcut, because phenotype annotation provenance cannot be separated from legitimate background knowledge by ablation alone. Gene Ontology, Reactome, protein interaction, drug counts, supervision counts, and disease phenotype profiles remained in both ablations.

\subsection{Matched feature construction and the secondary units}

The unpruned ensemble kept the primary advantage. With feature construction reading the full background graph, five-seed macro mean reciprocal rank was $0.022261 \pm 0.002223$, against $0.022720 \pm 0.001873$ for the original pruned ensemble and 0.012229 for BioPathNet (Table~\ref{tab:checks}). The paired macro difference, unpruned minus pruned, was $-0.000459 \pm 0.001929$, which is within seed noise. Micro mean reciprocal rank moved the other way, $0.015024 \pm 0.000591$ unpruned against $0.014626 \pm 0.000322$ pruned. Six-group mean reciprocal rank was $0.027564 \pm 0.003972$ unpruned. Filtered Hits at 10 was $0.039608 \pm 0.002587$, Hits at 100 was $0.150138 \pm 0.002446$, and macro mean rank was $3{,}860.6 \pm 29.3$. The unpruned ensemble beat BioPathNet in 9 of 13 units and in 4 of 6 co-withholding groups, the same win counts as the pruned ensemble. The pruning asymmetry therefore does not explain the ensemble advantage.

Excluding the three configuration-selection probes, the original ensemble macro mean reciprocal rank over the remaining 10 units was $0.027004 \pm 0.002478$ against 0.011633 for BioPathNet, with ensemble wins in 9 of 10 units. Table~\ref{tab:checks} places that 10-unit value beside the Macro13 values so the probe exclusion is visible next to the headline average.

The frozen ensemble on the 16 secondary units gave a mixed result, and it is not fully independent confirmation. Macro mean reciprocal rank was $0.022665 \pm 0.001548$ for the ensemble, against 0.015980 for BioPathNet and 0.012872 for consensus, with ensemble wins in 10 of 16 units against each comparator. Filtered Hits at 10 was $0.053372 \pm 0.004111$ and Hits at 100 was $0.185730 \pm 0.002878$. However, micro mean reciprocal rank favored BioPathNet, $0.009294 \pm 0.001033$ for the ensemble against 0.015961 for BioPathNet, and six-group mean reciprocal rank also favored BioPathNet, $0.017951 \pm 0.001223$ against 0.022797. The secondary macro advantage is therefore concentrated in small units, and it does not hold under test-association weighting or group weighting. All 16 secondary units share a co-withholding cluster with primary units, so no cluster-disjoint secondary subset exists. The secondary check repeats the unit-equal average on related diseases. It does not independently confirm the primary result on new disease clusters. Secondary BioPathNet values come from one seed, while ensemble values average five seeds.

\begin{table}[htbp]
\centering
\footnotesize
\caption{The ensemble advantage survives matched feature construction on primary units, and the secondary check is mixed. The task is disease-holdout gene ranking. Primary units are the 13 main units with at least 50 withheld associations, at least 10 background context edges, and withheld associations equal to at most 5\% of the supervision gene list. The 10 non-probe units are the primary units after excluding three configuration-selection probes. Secondary units are 16 additional units with 20 to 49 withheld associations, fewer than 10 context edges, or both. Mean reciprocal rank (MRR) averages $1/\mathrm{rank}$ over true genes, so higher is better. Macro MRR weights disease units equally, micro MRR weights test associations equally, and group MRR weights co-withholding groups equally. Filtered Hits at 10 and 100 are the shares of true genes ranked 10 or better and 100 or better after other true target genes are removed while each gene is graded; ties count against the graded gene. Ensemble entries show the five-seed mean $\pm$ seed standard deviation (SD) on one line, where the number after $\pm$ measures variation across random seeds, not a confidence interval. BioPathNet primary values average three seeds per unit, BioPathNet secondary values come from one seed, and consensus, the equal percentile-rank average of degree and personalized PageRank, is deterministic. Dashes mean that metric was not reported for the 10-unit block, not that the value was zero. Bold marks the highest mean within each block and metric column, with bold on the mean only when an SD is shown.}
\label{tab:checks}
\fontsize{7.5}{9.5}\selectfont
\setlength{\tabcolsep}{1.5pt}
\begin{tabular*}{\textwidth}{@{\extracolsep{\fill}}lrrrrr@{}}
\toprule
\textbf{Check} & \shortstack[r]{\textbf{Macro MRR}\\\textbf{mean $\pm$ SD}} & \shortstack[r]{\textbf{Micro MRR}\\\textbf{mean $\pm$ SD}} & \shortstack[r]{\textbf{Group MRR}\\\textbf{mean $\pm$ SD}} & \shortstack[r]{\textbf{Hits at 10}\\\textbf{mean $\pm$ SD}} & \shortstack[r]{\textbf{Hits at 100}\\\textbf{mean $\pm$ SD}} \\
\midrule
\multicolumn{6}{@{}l}{\textit{Primary 13 units}} \\
Ensemble, original & $\mathbf{0.022720}\pm0.001873$ & $0.014626\pm0.000322$ & $\mathbf{0.027989}\pm0.002814$ & $\mathbf{0.040119}\pm0.003934$ & $\mathbf{0.150932}\pm0.005016$ \\
Ensemble, unpruned & $0.022261\pm0.002223$ & $\mathbf{0.015024}\pm0.000591$ & $0.027564\pm0.003972$ & $0.039608\pm0.002587$ & $0.150138\pm0.002446$ \\
BioPathNet & 0.012229 & 0.012526 & 0.013585 & 0.019993 & 0.088397 \\
\midrule
\multicolumn{6}{@{}l}{\textit{10 non-probe units}} \\
Ensemble & $\mathbf{0.027004}\pm0.002478$ & --- & --- & --- & --- \\
BioPathNet & 0.011633 & --- & --- & --- & --- \\
\midrule
\multicolumn{6}{@{}l}{\textit{Secondary 16 units}} \\
Ensemble, frozen & $\mathbf{0.022665}\pm0.001548$ & $0.009294\pm0.001033$ & $0.017951\pm0.001223$ & $\mathbf{0.053372}\pm0.004111$ & $\mathbf{0.185730}\pm0.002878$ \\
BioPathNet & 0.015980 & \textbf{0.015961} & \textbf{0.022797} & 0.024988 & 0.125704 \\
Consensus & 0.012872 & 0.010739 & 0.013236 & 0.027815 & 0.114993 \\
\bottomrule
\end{tabular*}
\end{table}

\subsection{Calibrated training-disease selection supports transferable structure in most units}

Answer-guided training-disease selection reached macro mean reciprocal rank 0.141778 on true test sets against rich matched-random mean 0.098785, with paired random 95th percentile 0.108909 and paired random standard deviation 0.006189. The random level alone was about 8.1 times the BioPathNet value, so the true level without that random level would quote selection multiplicity as signal. The calibrated excess was 0.042993 at macro scale, and the true macro value exceeded all 1,000 paired rich macro replicates. Unit percentiles are midrank percentiles, defined as the share of random values below the true value plus half the share tied with it, multiplied by 100. Counts are unadjusted for multiplicity and group dependence. Per unit, true values sat at or above the 95th percentile of their rich matched-random distributions in 9 of 13 units. Units below that level were Hutchinson-Gilford progeria syndrome at percentile 12.0, Fontaine progeroid syndrome at 82.0, mandibular hypoplasia-deafness-progeroid syndrome at 91.4, and diabetes mellitus transient neonatal 3 at 86.8. With disclosed-band training diseases excluded from both true and random arms, true macro mean reciprocal rank was 0.132735 against rich random mean 0.096621 and paired random 95th percentile 0.106566, with 8 of 13 units at or above the 95th percentile. Oracle excess supports transferable structure in most units. It does not establish that a target-label-free rule can find the training diseases without answers. Appendix B reports the second training-disease family, degree-and-distance matching, band sensitivity, and controls.

\subsection{BioPathNet ranking signal and popularity shortcuts}

Label-shuffle controls confirmed that training supervision drove BioPathNet predictions. Shuffling disease-gene labels reduced probe mean reciprocal rank by 59.4\% to 98.2\%, depending on probe and shuffle mode. The original disease-gene pairing mattered. Retaining disease-phenotype edges also mattered: in the three-probe design ablation, it improved test mean reciprocal rank by a mean of 73.2\% relative to dropping those edges. That configuration was selected using probe test outcomes, and the probes remained in the primary roster.

Anatomy add-back did not improve the tested rankings. In Parkinson disease completion, degree mean reciprocal rank was 0.00817 with the central nervous system anatomy subset and 0.00831 without it. Personalized PageRank was 0.00752 with anatomy and 0.00656 without it. Hits at 10 were unchanged for both rules, and bootstrap confidence intervals overlapped. Across Alzheimer disease and Parkinson disease baseline checks, anatomy moved degree, PageRank, and diffusion proxy values by less than 0.001. Longer training was also tested and did not show a consistent improvement. Four-epoch Parkinson completion on the anatomy-expanded graph peaked at epoch 1 on validation mean reciprocal rank, 0.0195, then fell to 0.0158, 0.0168, and 0.01664 at epochs 2, 3, and 4 while training loss fell about threefold. A second disease-held-out pass on three probes was mixed and gave no consistent gain. The no-anatomy Parkinson completion run reached test mean reciprocal rank 0.01887 with the same Hits at 10 as the anatomy run. One pass on the reduced graph was therefore the selected regime. This result covers Parkinson disease completion and the central nervous system filtered anatomy subset. It does not show that the full anatomy family, or any other omitted relation family, would be uninformative in every setting.

BioPathNet outperformed each single-rule baseline on average, but this advantage did not persist against their consensus on primary filtered shortlists, and it did not persist against the ensemble in most groups. Short phenotype paths remained available to every method. The consensus combined the two measured shortcut signals, popularity and diffusion. The ensemble combined phenotype transfer, training-disease supervision structure, and graph-profile features more effectively at the top of the list.

\subsection{Seen-disease completion and temporal recovery}

\begin{figure}[htbp]
\centering
\includegraphics[width=0.90\textwidth]{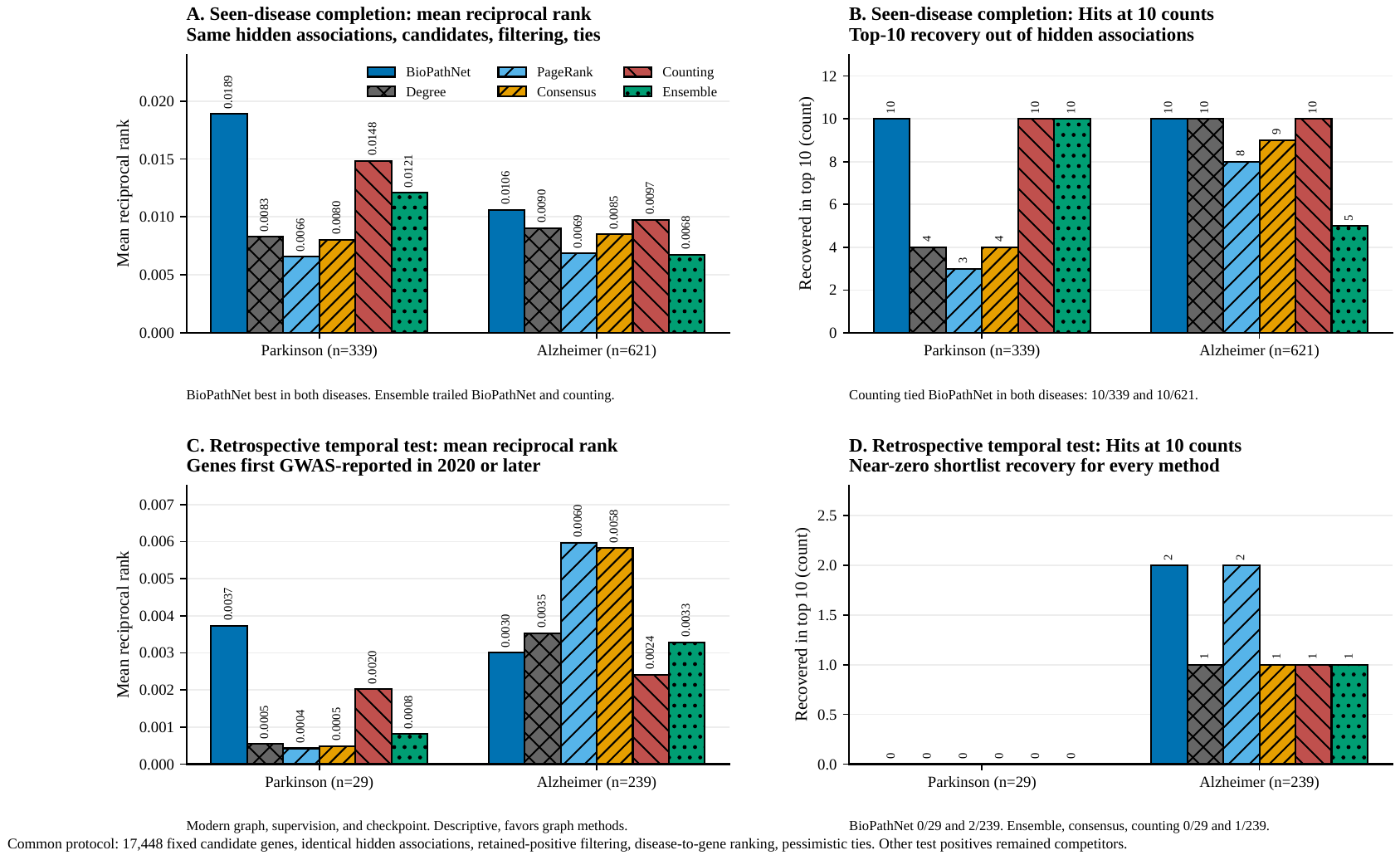}
\caption{BioPathNet leads seen-disease completion, counting ties its top-10 recovery, and later-reported genes are recovered near zero by every method. Unlike disease holdout, seen-disease completion retained most of each disease profile in training and hid 5\% of its associations for grading. The hidden completion sets contained Parkinson $n=339$ and Alzheimer $n=621$ associations, where $n$ is the number of hidden true associations. The retrospective temporal check graded genes first reported in 2020 or later and absent from retained labels, with Parkinson $n=29$ and Alzheimer $n=239$. Methods were BioPathNet, degree, personalized PageRank, their consensus, supervision counting, and the ensemble. All methods shared the same 17,448 fixed candidate genes, hidden associations, retained-positive filter, other test positives as competitors, and pessimistic tie rule, meaning ties count against the graded gene. (A, B) The panels show completion mean reciprocal rank (MRR), the average of $1/\mathrm{rank}$ over hidden true associations, and Hits at 10 counts, meaning how many hidden associations ranked 10 or better. (C, D) The panels show the same two metrics for the temporal check. Higher is better in every panel. The temporal graph, supervision, and checkpoint were modern, so C and D are descriptive, not prospective. Full values are in Supplementary Table~\ref{tab:temporal-completion}.}
\label{fig:temporal-completion}
\end{figure}

No matched random-edge split was evaluated with the same BioPathNet configuration, candidate universe, comparators, and grading protocol. Seen-disease completion is therefore a related interpolation check in a seen-disease setting, not an estimate of the effect of split design alone, and its BioPathNet arm used a rank-loss objective rather than the disease-held-out binary cross-entropy objective. Under the common protocol, BioPathNet had the best completion mean reciprocal rank and Hits at 100 in both diseases (Figure~\ref{fig:temporal-completion}, Supplementary Table~\ref{tab:temporal-completion}). In Parkinson disease, mean reciprocal rank was 0.018870 for BioPathNet, 0.014838 for supervision counting, 0.012072 for the ensemble, and 0.008046 for consensus. In Alzheimer disease, it was 0.010610 for BioPathNet, 0.009744 for counting, 0.008490 for consensus, and 0.006759 for the ensemble. The ensemble therefore trailed BioPathNet and counting on completion mean reciprocal rank in both diseases; its disease-held-out advantage did not extend to seen-disease completion. Hits at 100 showed the same ordering at the top: BioPathNet recovered 100 of 339 Parkinson associations and 100 of 621 Alzheimer associations, against 69 and 89 for counting, 29 and 69 for consensus, and 31 and 48 for the ensemble. Top-10 recovery was different. Counting tied BioPathNet in both diseases, 10 of 339 in Parkinson disease and 10 of 621 in Alzheimer disease. Pooled across both diseases, BioPathNet and counting each recovered 20 of 960 hidden associations in the top 10, against 15 of 960 for the ensemble and 13 of 960 for consensus.

Locus grading showed why trained-on recovery must not be read as discovery. When known genes were in training supervision, BioPathNet ranked at least one known gene first at 90.4\% of Parkinson loci and 95.4\% of Alzheimer loci. Analytic chance was already 67.7\% and 73.4\%, because many loci had few candidates. A lookup rule that always picks a training positive scores 100\% on those panels by construction. Withheld known genes were different. After masking trained-on genes and restricting to Open Targets covered loci, Parkinson disease scored 0.750 for BioPathNet, 1.000 for L2G, and 0.875 for degree, on 8 loci. Alzheimer disease scored 0.611 for BioPathNet, 0.444 for L2G, and 0.556 for degree, on 18 loci. Analytic chance was 0.658 and 0.557. Pooled across both diseases, BioPathNet and degree each succeeded at 17 of 26 loci. High accuracy on trained-on loci did not carry over to withheld genes.

Temporal recovery was near zero for every method on identical query sets. For genes first GWAS-reported in 2020 or later and absent from retained training and validation positives, BioPathNet recovered 0 of 29 Parkinson genes and 2 of 239 Alzheimer genes in the top 10. The ensemble, consensus, and counting each recovered 0 of 29 and 1 of 239. Degree and PageRank recovered 0 of 29 in Parkinson disease and 1 of 239 and 2 of 239 in Alzheimer disease. Pooled top-10 recovery was 2 of 268 for BioPathNet and PageRank and 1 of 268 for every other method. Temporal mean reciprocal rank was also small for all methods, with macro averages across the two diseases of 0.003364 for BioPathNet, 0.003194 for PageRank, 0.003156 for consensus, 0.002216 for counting, 0.002047 for the ensemble, and 0.002038 for degree. Because the checkpoint, supervision, and background graph were modern, this check favored graph methods. Near-zero shortlist recovery under those conditions is a conservative failure signal, not a prospective estimate.

\subsection{Published drug-repurposing splits do not isolate unseen diseases}

The published BioPathNet drug-repurposing splits were reanalysed on their own released splits, with no retraining (Appendix~\ref{app:published-splits}). Diseases designated for zero-shot evaluation remained in training supervision in four of five disease areas, through other drug-disease relations: anemia 3 of 11 indication test diseases, cardiovascular 2 of 43, cell proliferation 4 of 156, and mental health 3 of 33. A no-training disease-similarity rule, ranking drugs by their use in the ten diseases most similar to the target by shared genes, exceeded published BioPathNet in cardiovascular indication on mean reciprocal rank (0.3849 versus 0.2300), Hits at 10 (0.4305 versus 0.3000), and area under the precision-recall curve (0.1871 versus 0.1351). On adrenal indication it nearly tied mean reciprocal rank (0.8288 versus 0.8300) and exceeded precision-recall area (0.8107 versus 0.7939). BioPathNet retained large mean reciprocal rank margins in the other three areas: anemia 0.4580 versus 0.2192, cell proliferation 0.6100 versus 0.4618, and mental health 0.3610 versus 0.1344. Simple rules also captured much of the published margin in other tasks: personalized PageRank captured 71.2\% of published gene-function mean reciprocal rank, and degree captured 64.4\% of published synthetic-lethality mean reciprocal rank at threshold 0.3. Published zero-shot evidence therefore does not measure unseen-disease discovery unless split leakage is corrected and disease-similarity, degree, and diffusion baselines are reported.

\clearpage
\section{Discussion}

In this benchmark, BioPathNet had higher primary mean reciprocal rank than degree and personalized PageRank individually, but no clear advantage over their combination, and it trailed a target-label-free ensemble on the same benchmark data in most disease groups. That distinction is important because a trained model should not be compared only with the weakest simple explanation. Popularity and diffusion carry different information, and a fixed consensus can combine them without training. Phenotype transfer and training-disease supervision structure carry further information that the ensemble combined more effectively at the top of the list. Neither the consensus nor the ensemble was prespecified, and both advantages therefore still need independent confirmation on new diseases. One design asymmetry has now been tested directly. The original ensemble feature construction pruned excluded-disease background edges while BioPathNet and PageRank retained them. The unpruned rerun, which read the full background graph, kept the primary advantage with a paired macro difference within seed noise, indicating that this asymmetry does not explain the result. The frozen secondary check adds only limited confirmation. Its unit-equal average favored the ensemble, but test-association weighting and group weighting favored BioPathNet, the advantage was concentrated in small units, and every secondary unit shares a co-withholding cluster with primary units, and no cluster-disjoint confirmation therefore exists in this cohort. A second design asymmetry still limits causal reading. Held-out targets also differ in query form from training diseases: training diseases have direct gene supervision, while held-out targets enter through phenotype context, which matrix factorization and phenotype-similarity voting use by design. Their dependence on disease phenotype profiles was not ablated.

Three mechanisms may explain the ensemble result, and each is supported by the reported checks. First, the held-out disease entered through its phenotype profile, while training diseases had direct gene supervision. Matrix factorization and phenotype-similarity voting were built for that disease-held-out query form: they map phenotype similarity to training-disease gene sets. Second, training-disease supervision contained transferable structure. Each ensemble component beat BioPathNet on macro mean reciprocal rank, and calibrated training-disease selection exceeded matched-random search in most units. Third, gradient boosting received explicit phenotype overlap, diffusion, training-disease-transfer, pathway, popularity, and annotation features, allowing it to learn threshold and interaction rules without discovering those quantities through message passing. The combination then improved micro performance even though each component trailed BioPathNet on micro performance alone. These results support a representation and transfer explanation: much of the recoverable signal was phenotype-mediated transfer from training diseases plus popularity and diffusion, not evidence that six layers of path composition extracted additional disease-specific structure. They do not establish oversmoothing or insufficient capacity as the cause. Those mechanisms were not isolated. Undertraining does not explain the gap in the tested settings: four-epoch Parkinson completion peaked at epoch 1, and a second disease-held-out pass on three probes gave no consistent gain. A stronger graph model, a fuller graph, or a training objective aligned with phenotype-query transfer might close the gap. The anatomy result narrows one version of that objection: adding 1,397,674 central nervous system anatomy edges nearly doubled the graph, was near-constant across candidate genes, and gave no measured lift in Parkinson disease completion, and those edges therefore increased graphics processing unit work without improving ranking in that test. The full anatomy family and other omitted families remain untested.

The seen-disease setting bounds that mechanism claim. When most of the Parkinson disease or Alzheimer disease profile remained in training, BioPathNet achieved effective interpolation ranking: it had the best completion mean reciprocal rank and Hits at 100 in both diseases, while the phenotype-guided ensemble trailed BioPathNet and supervision counting on mean reciprocal rank in both. The ensemble advantage is therefore specific to the disease-held-out query form tested here, not a general ranking advantage. Even in completion, simple counting matched BioPathNet top-10 recovery in both diseases, indicating that the BioPathNet advantage lay mainly beyond the shortest inspectable shortlist. The retrospective temporal check was weaker for every method: top-10 recovery of genes first reported in 2020 or later was near zero despite seen-disease training, a modern background graph, and modern supervision favoring graph methods. That pattern separates interpolation among known associations from recovery of later-reported genes. A method can rank held-out pieces of a known disease profile better than simple rules and still fail to place future-reported genes where follow-up would inspect them.

Mean reciprocal rank summarizes the full reciprocal-rank distribution and can improve without increasing Hits at 10 or Hits at 100. A small number of rank-1 or rank-2 hits can dominate the mean. On the primary diseases, consensus macro-average filtered Hits at 10 was higher than BioPathNet by 0.51 percentage points and Hits at 100 by 1.36 percentage points. Ensemble filtered shortlist values were higher still, while ensemble mean rank was worse. All methods recovered small fractions of recorded associations. The supported claim is a descriptive ordering on these units, not established laboratory or clinical utility.

The mixed group pattern limits the conclusion. The ensemble lost in progeria and maturity-onset diabetes groups, and calibrated training-disease excess was absent or unresolved in several progeria and neonatal diabetes units. Recoverable signal is concentrated by disease group, not uniform. A stronger graph model, a fuller graph, or better labels might close the gap. Longer training did not help where tested, and the tested central nervous system anatomy subset did not help where tested. Other omitted graph material remains an open scope limit, not a tested null. This study shows that one path-based configuration on a reduced graph did not capture all available top-rank signal in most groups tested.

These results apply only to this BioPathNet configuration, reduced graph, recorded-association labels, the selected training regime, and this evaluation cohort of segmental progeroid aging models, neurodegenerative disorders, and monogenic metabolic disorders. The 5\% cap excluded common late-life diseases with very large recorded gene lists from the primary cohort, and the recorded labels are noisy associations rather than validated causal genes, and the results therefore do not describe common late-life disease ranking or causal gene discovery. Neonatal diabetes is a monogenic metabolic disorder in this cohort, not an aging disease. The aging relevance rests on the progeroid models and on neurodegeneration, and it should not be read as a claim about aging diseases in general. The configuration was selected on three probe diseases that stayed in the roster. Units were dependent within co-withheld sets. The split used held-out labels to choose related diseases to withhold, and indirect phenotype paths remained. Ensemble training-disease eligibility inherited that held-out-label-based curation. Hyperparameter predeclaration timing is unverifiable, nested validation was not performed for the ensemble, phenotype provenance is not fully separable, and training-disease-selection percentiles carry no multiplicity or dependence adjustment. Dedicated clinical phenotype-prioritization tools were not evaluated.

Before accepting a discovery claim, evaluators should require disease-level holdout when the claim concerns an unseen disease, degree and diffusion baselines plus a fixed consensus under one grading protocol, and filtered top-rank recovery beside mean reciprocal rank. A target-label-free ensemble or comparable baseline on the same benchmark data should also be reported, with macro, micro, and group values together, because macro gains can concentrate in small units. Locus results should split trained-on and withheld known genes, with masking, coverage, analytic chance, meaning the expected top-1 rate from locus size and candidate count alone, and a degree baseline. Answer-guided training-disease benchmarks should always be reported beside matched-random levels from the identical search. These checks reduce the risk of mistaking memorization, popularity, diffusion, selection multiplicity, or grading artifacts for discovery.

\section{Conclusions}

Under disease-cluster holdout on a reduced OptimusKG graph, BioPathNet beat degree and personalized PageRank separately on average. Against their equal rank-average consensus, it nearly tied on primary mean reciprocal rank, won only a minority of diseases, and produced worse primary filtered top-10 and top-100 shortlists. Against a non-prespecified target-label-free ensemble on the same benchmark data, it trailed on macro, micro, and six-group mean reciprocal rank and in four of six disease groups, while leading in progeria and maturity-onset diabetes groups. BioPathNet captured ranking signal, but showed no consistent ranking advantage over the non-prespecified consensus and trailed the non-prespecified ensemble in this withheld-disease gene-ranking test across segmental progeroid aging models, neurodegenerative disorders, and monogenic metabolic disorders. The ensemble advantage survived matched unpruned feature construction on the primary units. On the secondary units, the frozen ensemble led only on the unit-equal average, while BioPathNet led under test-association and group weighting, and no secondary unit was cluster-disjoint from the primary units. The ensemble macro gain was concentrated in small units and two disease groups, its micro gain was smaller, and its mean rank did not improve. The supported mechanism is explicit phenotype-mediated transfer from training diseases combined with graph-profile features. The benchmark data contain additional top-rank signal that BioPathNet did not capture in most groups. In seen-disease completion, BioPathNet had the best average ranking and top-100 recovery, counting tied its top-10 recovery, the ensemble trailed both, and retrospective recovery of genes first reported in 2020 or later remained near zero for every method.

\section*{Data availability}
Data related to this project are available in the public repository at \url{https://github.com/Abolfazl-Alipour/aging-kg-ensemble-benchmark}, with model checkpoints in release v1.0 at \url{https://github.com/Abolfazl-Alipour/aging-kg-ensemble-benchmark/releases/tag/v1.0}.

\section*{Code availability}
Code related to this project is available in the public repository at \url{https://github.com/Abolfazl-Alipour/aging-kg-ensemble-benchmark}.

\section*{Author contributions}
Abolfazl Alipour conceived the study, built the benchmark, ran the analyses, and wrote the manuscript.

\section*{Competing interests}
The author declares no competing interests.

\appendix
\setcounter{figure}{0}
\renewcommand{\thefigure}{S\arabic{figure}}
\renewcommand{\theHfigure}{S\arabic{figure}}
\renewcommand{\figurename}{Supplementary Figure}
\setcounter{table}{0}
\renewcommand{\thetable}{S\arabic{table}}
\renewcommand{\theHtable}{S\arabic{table}}
\renewcommand{\tablename}{Supplementary Table}
\scriptsize
\section{Input and leakage checks}

The analysis used the 13 primary benchmark files and saved baselines. All 13 units shared a background graph file with 1,431,945 rows. A withholding-list count field recorded 1,420,095 rows. The 11,850-row difference corresponds to the disease-phenotype rows retained in the background graph. Eligible training diseases were retained supervision sources, 547 to 637 per unit. Overlap with the target, cluster mates, withheld ancestors, and overlap-withheld diseases was zero in every unit. Target training supervision rows were zero. No direct background edge ran from a target disease to any test, validation, or known positive gene. Background phenotype association rows were phenotype to gene only, including 768,844 phenotype-to-gene edges. Target context was retained phenotype links, 8 to 96 per unit, plus a few ontology and drug links. Any background signal about the target must travel through phenotype, parent disease, or drug nodes first.

Validation labels were used only in the target-gene grading filter and final grading or labelled diagnostics in non-oracle arms. They were not used for features, training, training-disease selection, weights, or tuning. Which diseases were withheld was chosen using held-out labels, because the withholding lists used overlap with the held-out labels. The shared background graph file was not rebuilt per unit. BioPathNet and PageRank therefore retained background paths through withheld cluster mates and excluded diseases, although their supervision was withheld. Ensemble feature construction dropped background edges incident to excluded diseases, except target phenotype edges. Disclosed-band diseases, with overlap coefficient about 0.15 to below 0.30, were retained as training diseases in full in primary arms and removed only in named sensitivity arms.

Recomputed degree, PageRank, and consensus grading matched the saved mean reciprocal rank, Hits at 10, Hits at 100, and mean rank values. A second recount matched the aggregate values within $10^{-9}$.

\section{Controls, rich nulls, and training-disease selections}

Sixteen ranking, tie, filtering, training-disease exclusion, and random-repetition unit tests passed. A planted synthetic disease control and a visible-disease control each passed in 13 of 13 units. These check the pipeline mechanics, not sensitivity. Partial-copy controls passed the tie calculations in 780 replicates. Matched-random arms used 1,000 sets per unit, with the full training-disease selection repeated on every set.

Two training-disease families were calibrated. The greedy weighted family in the main text reached true macro mean reciprocal rank 0.141778 against degree-and-distance matched-random mean 0.061225 and rich matched-random mean 0.098785. Rich matching added supervision degree to degree band and distance. It raised the random level and shrank the gap without closing it at macro scale. True values were at or above the 95th percentile in 12 of 13 units under degree-and-distance matching and in 9 of 13 units under rich matching. A top-$K$ similarity family, which scores genes by summed similarity over the best $K$ training diseases, where $K$ is the number of training diseases summed, and selects the similarity measure and $K$ combination on the graded set, reached true macro mean reciprocal rank 0.054025 against degree-and-distance random mean 0.015720 and rich random mean 0.023763. True values were at or above the 95th percentile in 10 of 13 units under both nulls. Hutchinson-Gilford progeria syndrome showed no training-disease excess in either family. Fontaine progeroid syndrome, mandibular hypoplasia-deafness-progeroid syndrome, and diabetes mellitus transient neonatal 3 were mixed or unresolved under rich greedy matching. Rich matching still leaves PageRank, phenotype profile, and pathway membership unmatched, so a richer null could move percentiles further in either direction.

Training-disease selections were compact: 10 to 35 training diseases per unit, covering 42\% to 85\% of test genes, against 81\% to 91\% for all eligible training diseases. An unweighted phenotype-cosine phenotype-similarity vote, distinct from the inverse-document-frequency weighted ensemble vote, scored macro mean reciprocal rank 0.010931, below BioPathNet. Band exclusion reduced greedy calibrated excess from 0.042993 to 0.036114. In the top-$K$ family, Werner syndrome selected training diseases were disclosed-band diseases. Hutchinson-Gilford progeria syndrome showed no calibrated excess in either family.

\section{Profile indistinguishability ladder}

A profile bound asks how well any rule could do if its score depended only on a stated binned gene profile, with classes ordered using test labels. Rich profiles make almost every gene unique, so an oracle ordering can place test genes first without indicating deployable signal. The fine profile value is therefore reported with class sizes as a description of profile uniqueness. It does not bound models that use finer features, neighbor identity, learned embeddings, gene text, or outside knowledge.

\begin{table}[h]
\centering
\small
\caption{Only the coarsest gene profile falls below BioPathNet, and it bounds only that profile. This diagnostic used the 13 primary disease-holdout units. Each row groups candidate genes into classes with the same binned feature profile, orders the classes using test labels, and averages reciprocal rank over random ordering within each class; this oracle ordering uses answers and is not a deployable ranking method. Features is the number of binned features defining a profile. Mean classes per unit is the rounded mean number of distinct profile classes. Mean median test class is the rounded mean, over units, of the median class size among test genes. Average-tie value is the resulting mean reciprocal rank scale value, where 1 is perfect and higher means genes are more distinguishable. Fine and moderate profiles make almost every gene unique, so values near 1 show distinguishability, not usable signal. Average-tie values are at or above pessimistic-tie values for a fixed profile, because average ties give tied genes their average rank while pessimistic ties give the worst occupied rank. No value is bold because the rows are diagnostic profile resolutions, not competing methods.}
\label{tab:profile-ladder}
\begin{tabularx}{\textwidth}{@{}p{3.2cm} R R R R@{}}
\toprule
\textbf{Profile} & \textbf{Features} & \textbf{Mean classes per unit} & \textbf{Mean median test class} & \textbf{Average-tie value} \\
\midrule
Fine & 55 & 16,537 & 1.0 & 0.998442 \\
Moderate & 20 & 15,246 & 1.0 & 0.962585 \\
Core & 8 & 6,206 & 2.2 & 0.511504 \\
Coarse ladder 1 & 8 & 1,254 & 38.9 & 0.114406 \\
Coarse ladder 2 & 4 & 31 & 1,893.8 & 0.003414 \\
\bottomrule
\end{tabularx}
\end{table}

\begin{figure}[htbp]
\centering
\includegraphics[width=0.90\textwidth]{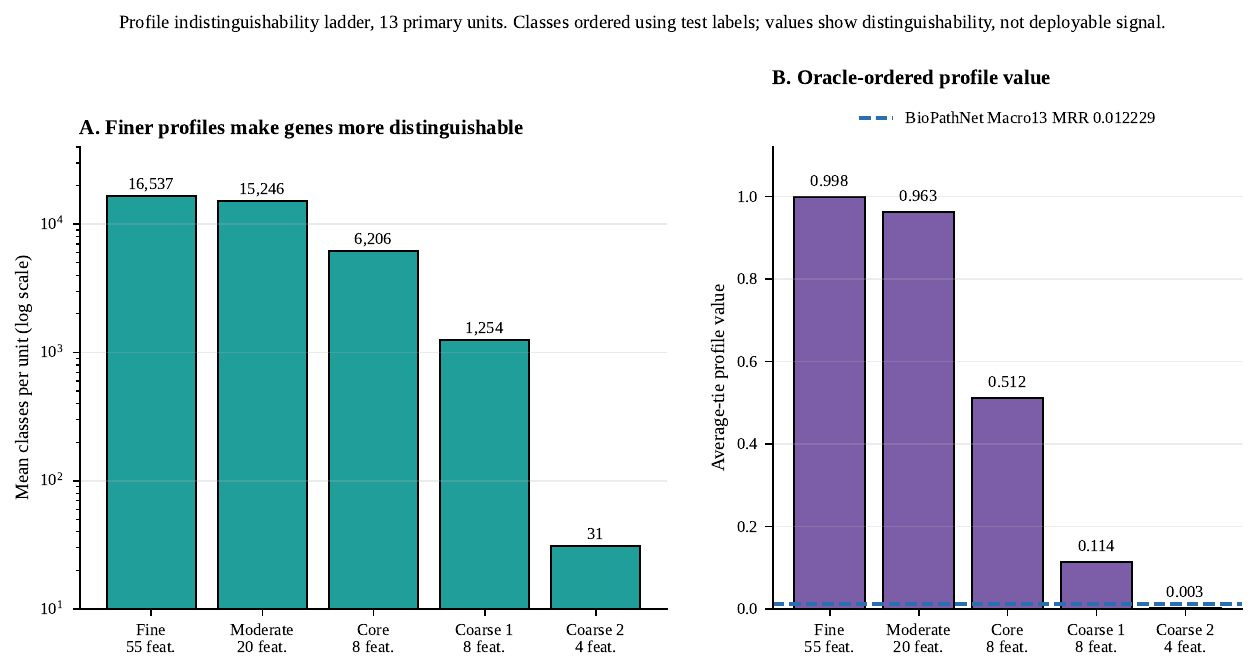}
\caption{Finer gene profiles distinguish more candidate genes, and oracle ordering then gives larger profile values. This figure visualizes Supplementary Table~\ref{tab:profile-ladder} for the 13 primary disease-holdout units. Each profile groups candidate genes into classes with the same binned features. Panel A shows the mean number of profile classes per primary unit on a logarithmic scale, so equal vertical distances mean equal fold changes. Panel B shows the average-tie value when classes are ordered using test labels and genes are randomly ordered within classes. That value is on a mean reciprocal rank scale, where 1 is perfect and higher means greater distinguishability. The dashed line marks BioPathNet Macro13 mean reciprocal rank at 0.012229, averaged equally over the 13 primary units. Values near one show gene distinguishability rather than deployable ranking signal, because the class ordering used test answers.}
\label{fig:app-profile}
\end{figure}

Supplementary Figure~\ref{fig:app-profile} visualizes these values.

Profiles group candidate genes by binned graph features. The fine profile uses 55 features, moderate uses 20, core uses eight named features (distance, saved degree, supervision degree, personalized PageRank, shared phenotype count, phenotype count, Gene Ontology count, and pathway count), coarse ladder 1 uses eight coarsely binned features, and coarse ladder 2 uses four. Different binning explains why two eight-feature profiles give different class counts. For scale, suppose 100 genes share one profile and one gene is true. A profile-only rule must tie all 100, and expected reciprocal rank is about 0.052. That value is the profile bound. If each gene has a unique profile, the same calculation gives a value near 1. That value reflects gene distinguishability rather than knowledge of which unique gene is true. Adamic-Adar common-neighbor scoring, a target-label-free graph-proximity rule, reached macro mean reciprocal rank 0.011552 and Hits at 10 0.0270, close to BioPathNet and consensus. Distance and two-hop scores were near zero under pessimistic ties because most test genes share distance two with about fifteen thousand competing candidate genes. Those values reflect the tie penalty and do not by themselves measure the information in proximity.

\section{Pathway diagnostic}

A labelled diagnostic compared within-set pathway sharing of test genes against 200 degree-matched random gene sets. Test labels defined the set, and the diagnostic played no part in ranking. Gene Ontology sharing was saturated near one for test and random sets, so that statistic is uninformative. Mean pairwise Reactome Jaccard similarity was above the degree-matched random mean in 12 of 13 units, often above the 95th percentile. Test genes share pathway membership beyond degree matching in most units. The diagnostic does not test pathway extraction.

\section{Reanalysis of published BioPathNet drug-repurposing splits}
\label{app:published-splits}

The published BioPathNet tasks were reanalysed on their own released splits \cite{hu2026}. This was a CPU-only null and leakage analysis. No model was retrained, no checkpoint was downloaded, and published model values were compared in aggregate because per-example model scores were unavailable. The analysis therefore tests whether simple rules and split construction already explain published values. It does not reproduce BioPathNet training.

The zero-shot drug-repurposing construction did not match its stated unseen-disease design. In an unseen-disease test, no training example should touch a test disease. That condition failed. Test diseases remained in the background graph across disease-area splits, and between 16.4\% and 56.2\% of indication test pairs were already within two hops in the background graph alone. More directly, test diseases remained in training supervision in four of five disease-area splits: anemia 3 of 11 indication test diseases, cardiovascular 2 of 43, cell proliferation 4 of 156, and mental health 3 of 33. The retained supervision included other drug-disease relations touching the same disease, including indication, contraindication, and off-label use. A named trace was Diamond-Blackfan anemia: indication, contraindication, and off-label edges touching the test disease remained in supervision while other edges touching it were held out. The splitter filtered reverse test edges by disease list but did not purge supervision disease nodes, and relation-wise resplitting retained other edges touching test diseases. A test edge could therefore be hidden while the test disease itself remained in training.

A no-training disease-similarity rule was then evaluated on the same released indication splits. The rule ranked drugs by their use in the ten diseases most similar to the target disease by shared genes. It exceeded published BioPathNet values in cardiovascular indication: mean reciprocal rank 0.3849 versus 0.2300, Hits at 10 0.4305 versus 0.3000, and area under the precision-recall curve 0.1871 versus 0.1351. On adrenal indication, it nearly tied mean reciprocal rank, 0.8288 versus 0.8300, and exceeded precision-recall area, 0.8107 versus 0.7939. BioPathNet retained large mean reciprocal rank margins in the other three areas: anemia 0.4580 versus 0.2192, cell proliferation 0.6100 versus 0.4618, and mental health 0.3610 versus 0.1344. Performance therefore varied by disease area. The similarity rule matched or exceeded the published values in cardiovascular and adrenal settings, while BioPathNet remained clearly ahead on mean reciprocal rank in anemia, cell proliferation, and mental health. Simple statistics also captured much of the published margin in other tasks. Personalized PageRank captured 71.2\% of published gene-function mean reciprocal rank. Degree captured 64.4\% of published synthetic-lethality mean reciprocal rank at threshold 0.3.

Adapted CPU methods were also evaluated on the released indication splits. Counting scored drugs by indication frequency in retained supervision. Degree and personalized PageRank used the released graph. Their consensus averaged degree and PageRank percentile ranks. One adapted ensemble averaged percentile ranks from similarity top-10, PageRank, and counting. A second adapted ensemble added matrix factorization, with rank 64 and gene-profile kernel ridge mapping. Methods were specified before grading. The adapted ensembles did not exceed published BioPathNet overall. Similarity top-10 remained the only clear mean reciprocal rank and Hits at 10 win, in cardiovascular indication. The ensemble with matrix factorization nearly matched published anemia mean reciprocal rank, 0.452 versus 0.458, and exceeded published anemia Hits at 10, 0.673 versus 0.580. It performed poorly in cardiovascular indication because equal percentile averaging diluted the similarity signal with weaker PageRank and counting rankings. Degree and the degree plus PageRank consensus were near zero for drug ranking in these splits. Precision-recall area for adapted methods was disease-mean indication area. Published supplementary precision-recall area averages indication and contraindication. Those values are therefore not directly comparable and are not shown in Supplementary Table~\ref{tab:published-adapted}.

\begin{table}[htbp]
\centering
\footnotesize
\caption{Adapted central processing unit (CPU) methods did not exceed published BioPathNet overall on the released drug-indication splits, although BioPathNet margins varied by area. Each row is one disease area and each column is one method ranking drugs for indication. The first number in each cell is mean reciprocal rank (MRR), the average of $1/\mathrm{rank}$ over true drug indications, so 1 is perfect and higher is better. The number in parentheses is Hits at 10, the share of true drug indications ranked 10 or better, so 1.000 means all were in the top 10 and higher is better. For example, adrenal BioPathNet 0.830 (1.000) means MRR 0.830 and Hits at 10 share 1.000. BioPathNet had the highest MRR in four of five areas, but the adrenal margin over similarity was only 0.830 versus 0.829 and the anemia margin over Ensemble + MF was only 0.458 versus 0.452; its MRR margins were large in cell proliferation and mental health, and similarity led in cardiovascular. Counting scores drugs by indication frequency in retained supervision, PageRank is personalized PageRank diffusion on the released graph, Similarity ranks drugs by use in the ten diseases most similar to the target by shared genes, Ensemble equally averages percentile ranks from similarity, PageRank, and counting, and Ensemble + MF adds matrix factorization (MF) to that average. Published BioPathNet values are aggregate published values. Other methods used retained supervision only for scoring and test labels only for grading and known-positive filtering. Bold marks the highest MRR in each row and covers the whole MRR (Hits at 10) cell; bold does not mean that method also had the highest Hits at 10.}
\label{tab:published-adapted}
\scriptsize\setlength{\tabcolsep}{3pt}
\begin{tabular}{@{}l r r r r r r@{}}
\toprule
Area & BioPathNet & Counting & PageRank & Similarity & Ensemble & Ensemble + MF \\
\midrule
Adrenal & \textbf{0.830 (1.000)} & 0.789 (0.788) & 0.188 (0.394) & 0.829 (0.849) & 0.707 (0.879) & 0.786 (0.879) \\
Anemia & \textbf{0.458 (0.580)} & 0.311 (0.309) & 0.283 (0.473) & 0.219 (0.564) & 0.291 (0.418) & 0.452 (0.673) \\
Cardiovascular & 0.230 (0.300) & 0.032 (0.030) & 0.038 (0.056) & \textbf{0.385 (0.431)} & 0.051 (0.070) & 0.048 (0.083) \\
Cell proliferation & \textbf{0.610 (0.725)} & 0.108 (0.129) & 0.132 (0.269) & 0.462 (0.593) & 0.400 (0.499) & 0.422 (0.551) \\
Mental health & \textbf{0.361 (0.490)} & 0.001 (0.000) & 0.079 (0.143) & 0.134 (0.205) & 0.042 (0.091) & 0.059 (0.105) \\
\bottomrule
\end{tabular}
\end{table}

\begin{figure}[htbp]
\centering
\includegraphics[width=0.90\textwidth]{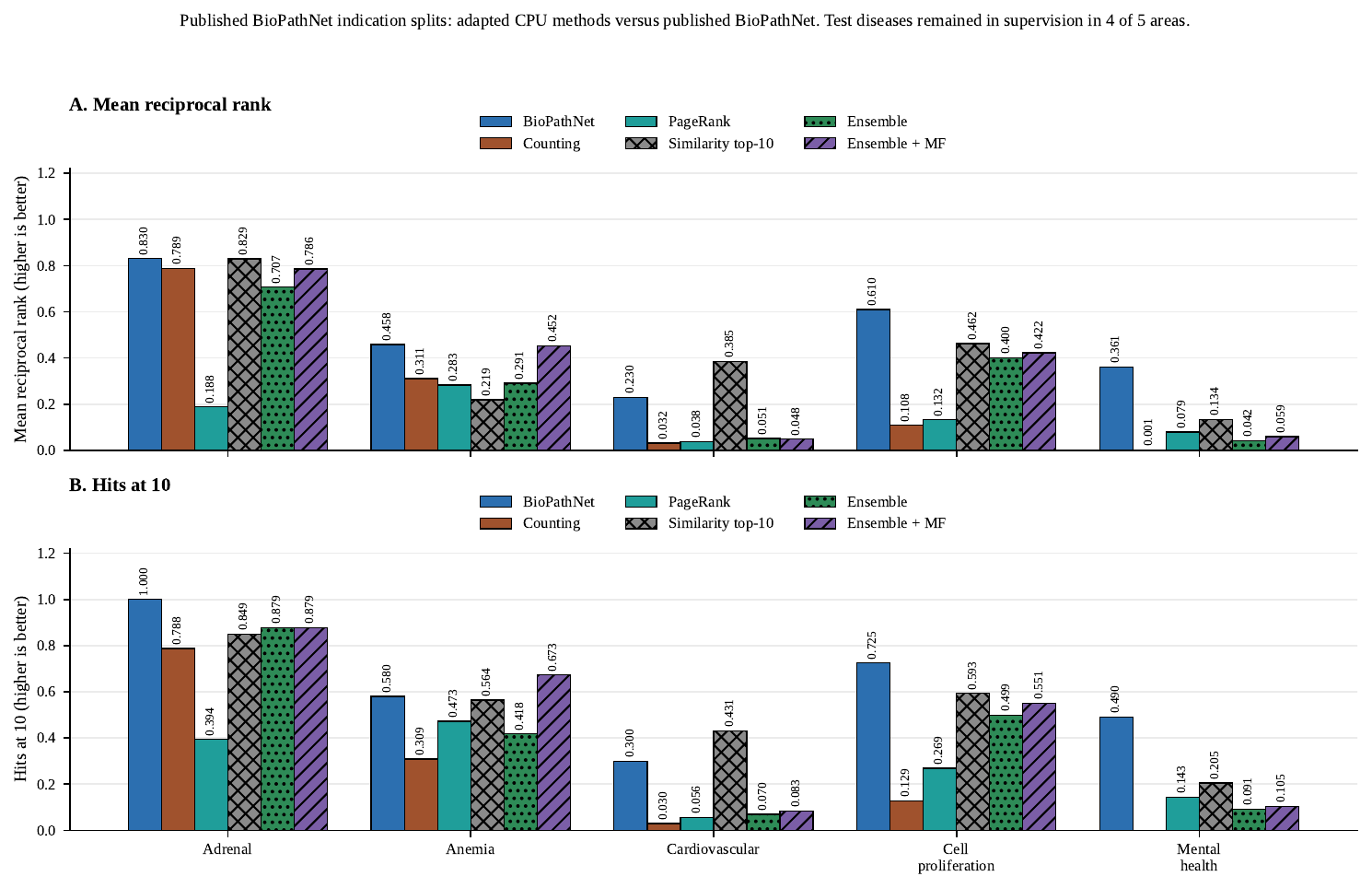}
\caption{Adapted central processing unit (CPU) methods did not exceed published BioPathNet overall on the released drug-indication splits, although BioPathNet margins varied by area. This figure visualizes Supplementary Table~\ref{tab:published-adapted}. Each disease area compares methods ranking drugs for indication. Panel A shows mean reciprocal rank (MRR), the average of $1/\mathrm{rank}$ over true drug indications. Panel B shows Hits at 10, the share of true drug indications ranked 10 or better. Higher is better in both panels, and 1 is perfect. BioPathNet had the highest MRR in four of five areas, but similarity nearly tied it in adrenal, Ensemble + MF nearly tied it in anemia, BioPathNet led by large MRR margins in cell proliferation and mental health, and similarity led in cardiovascular. Counting scores drugs by indication frequency in retained supervision, PageRank is personalized PageRank diffusion on the released graph, Similarity top-10 ranks drugs by use in the ten diseases most similar to the target by shared genes, Ensemble equally averages percentile ranks from similarity, PageRank, and counting, and Ensemble + MF adds matrix factorization (MF). Published BioPathNet values are aggregate published values, and adapted methods used retained supervision for scoring and test labels only for grading and known-positive filtering. Test diseases remained in training supervision in four of five areas.}
\label{fig:app-published-adapted}
\end{figure}

Supplementary Figure~\ref{fig:app-published-adapted} visualizes these values.

Published zero-shot drug-repurposing evidence therefore does not measure unseen-disease discovery unless split leakage is corrected and disease-similarity, degree, and diffusion baselines are reported. These results support disease-cluster holdout and fixed simple comparators in disease-gene evaluation.

\section{Clean common-protocol temporal and completion test}

Figure~\ref{fig:temporal-completion} and Supplementary Table~\ref{tab:temporal-completion} report the common-protocol seen-disease completion and retrospective temporal test. Every method used the same 17,448 fixed candidate genes, identical hidden associations, identical filtering of retained target training and validation positives, disease-to-gene ranking, and pessimistic ties. Completion hid 5\% of associations, Parkinson $n=339$ and Alzheimer $n=621$, while retaining the remaining target profile. Temporal queries were fixed-list genes first GWAS-reported in 2020 or later and absent from retained training and validation positives, Parkinson $n=29$ and Alzheimer $n=239$. The temporal checkpoint, supervision, and background graph were modern, so temporal values are descriptive and favor graph methods. A second calculation from the saved ranks matched the mean reciprocal rank values within $1.39\times10^{-17}$ and reproduced the Hits at 10 counts.

\begin{table}[htbp]
\centering
\footnotesize
\caption{BioPathNet leads seen-disease completion ranking, counting ties top-10 recovery, and temporal recovery is near zero. Completion retained most of each Parkinson or Alzheimer disease profile in training and hid 5\% of associations for grading. Temporal grading used genes first reported in 2020 or later and absent from retained labels; modern graph and supervision make those values descriptive rather than prospective. All methods ranked the same 17,448 fixed candidate genes under the retained-positive filter, with other test positives as competitors and pessimistic ties, meaning ties count against the graded gene. Mean reciprocal rank (MRR) averages $1/\mathrm{rank}$ over hidden true associations, so higher is better. Hits at 10 and Hits at 100 are recovered counts written as recovered/hidden, for example 10/339 means 10 of 339 hidden associations ranked 10 or better. Degree means gene popularity, PageRank means personalized PageRank diffusion, consensus equally averages their percentile ranks, counting scores supervision frequency, and ensemble combines gradient boosting, matrix factorization, and phenotype-similarity voting. Ensemble values average five random seeds; no $\pm$ term is shown in this table. Bold marks the highest value within each disease, test, and metric, and all tied highest values are bold.}
\label{tab:temporal-completion}
\begin{tabular}{@{}l l r r r r r r@{}}
\toprule
Disease & Method & \multicolumn{3}{c}{Completion} & \multicolumn{3}{c}{Temporal} \\
 & & MRR & Hits@10 & Hits@100 & MRR & Hits@10 & Hits@100 \\
\midrule
Parkinson & BioPathNet & \textbf{0.018870} & \textbf{10/339} & \textbf{100/339} & \textbf{0.003726} & \textbf{0/29} & 1/29 \\
 & Degree & 0.008280 & 4/339 & 34/339 & 0.000546 & \textbf{0/29} & 0/29 \\
 & PageRank & 0.006555 & 3/339 & 19/339 & 0.000425 & \textbf{0/29} & 0/29 \\
 & Consensus & 0.008046 & 4/339 & 29/339 & 0.000488 & \textbf{0/29} & 0/29 \\
 & Counting & 0.014838 & \textbf{10/339} & 69/339 & 0.002022 & \textbf{0/29} & \textbf{2/29} \\
 & Ensemble & 0.012072 & \textbf{10/339} & 31/339 & 0.000808 & \textbf{0/29} & 0/29 \\
\midrule
Alzheimer & BioPathNet & \textbf{0.010610} & \textbf{10/621} & \textbf{100/621} & 0.003002 & \textbf{2/239} & 6/239 \\
 & Degree & 0.009046 & \textbf{10/621} & 76/621 & 0.003530 & 1/239 & 8/239 \\
 & PageRank & 0.006862 & 8/621 & 39/621 & \textbf{0.005963} & \textbf{2/239} & 8/239 \\
 & Consensus & 0.008490 & 9/621 & 69/621 & 0.005825 & 1/239 & 8/239 \\
 & Counting & 0.009744 & \textbf{10/621} & 89/621 & 0.002410 & 1/239 & \textbf{10/239} \\
 & Ensemble & 0.006759 & 5/621 & 48/621 & 0.003286 & 1/239 & 5/239 \\
\bottomrule
\end{tabular}
\end{table}

Macro completion mean reciprocal rank across the two diseases was 0.014740 for BioPathNet, 0.012291 for counting, 0.009415 for the ensemble, 0.008663 for degree, 0.008268 for consensus, and 0.006709 for PageRank. Pooled completion Hits at 10 was 20/960 for BioPathNet and counting, 15/960 for the ensemble, 14/960 for degree, 13/960 for consensus, and 11/960 for PageRank. Pooled completion Hits at 100 was 200/960 for BioPathNet, 158/960 for counting, 110/960 for degree, 98/960 for consensus, 79/960 for the ensemble, and 58/960 for PageRank. Macro temporal mean reciprocal rank was 0.003364 for BioPathNet, 0.003194 for PageRank, 0.003156 for consensus, 0.002216 for counting, 0.002047 for the ensemble, and 0.002038 for degree. Pooled temporal Hits at 10 was 2/268 for BioPathNet and PageRank and 1/268 for degree, consensus, counting, and the ensemble.

\section{Disease-similarity variants on the disease-holdout cohort}
\label{app:similarity-variants}

Phenotype-similarity voting was already one ensemble component. Shared-gene disease similarity, used for drug ranking in the published-split reanalysis, cannot be computed for a withheld target disease without using its withheld gene labels. Phenotype similarity is the corresponding target-label-free form in this benchmark. Additional variants combined phenotype-similarity voting with degree and personalized PageRank. Scoring used retained training labels, the target phenotype profile, degree, and PageRank. Test labels were used only for grading. The top-10 variant summed similarity-weighted retained gene labels from the ten training diseases most similar to the target by inverse-document-frequency weighted phenotype cosine similarity. That cutoff was suggested by the published-split similarity rule after the primary results were known. Top-10 results therefore require confirmation on new diseases.

The top-10 phenotype-similarity vote scored primary mean reciprocal rank 0.023151, compared with 0.022720 for the ensemble, 0.015552 for the full phenotype-similarity vote, 0.012229 for BioPathNet, and 0.012066 for the degree plus PageRank consensus. On secondary units, top-10 voting scored 0.022291, compared with 0.022665 for the frozen ensemble and 0.015980 for BioPathNet. Combining the full vote with degree and PageRank improved over consensus in both cohorts, with primary mean reciprocal rank 0.016646 and secondary mean reciprocal rank 0.021107. Nine secondary units had no target phenotype profile, so phenotype voting was constant for those units. The top-10 macro advantage was concentrated in two small primary units, and top-10 voting trailed the ensemble on micro mean reciprocal rank, Hits at 10, Hits at 100, and mean rank.

\begin{table}[htbp]
\centering
\footnotesize
\caption{Top-10 phenotype-similarity voting was the strongest similarity variant on primary mean reciprocal rank, with mixed secondary maxima. The task is disease-holdout gene ranking. Primary means the 13 main units with at least 50 withheld associations, at least 10 background context edges, and withheld associations equal to at most 5\% of the supervision gene list. Secondary means 16 additional units with 20 to 49 withheld associations, fewer than 10 context edges, or both. Values average disease units equally within each cohort. Mean reciprocal rank (MRR) averages $1/\mathrm{rank}$ over true genes within each disease, so higher is better. Hits at 10 and Hits at 100 are filtered recovery shares, meaning the shares of true genes ranked 10 or better and 100 or better after other true target genes are removed while each gene is graded; ties count against the graded gene. Phenotype-similarity vote lets retained training diseases vote for their known genes, weighted by phenotype similarity to the target. Top-10 phenotype vote uses only the ten most phenotype-similar retained training diseases. Degree means gene popularity and PageRank means personalized PageRank diffusion from the target. Consensus and combined variants equally average the percentile ranks of their named parts. Bold marks the highest value within each cohort and metric among rows shown. The top-10 cutoff was suggested after the primary results were known, so top-10 results require confirmation on new diseases.}
\label{tab:similarity-variants}
\begin{tabular}{@{}l r r r r r r@{}}
\toprule
& \multicolumn{3}{c}{Primary, 13 units} & \multicolumn{3}{c}{Secondary, 16 units} \\
Method & MRR & Hits@10 & Hits@100 & MRR & Hits@10 & Hits@100 \\
\midrule
Phenotype-similarity vote & 0.015552 & 0.026208 & 0.083547 & 0.004443 & 0.004195 & 0.051067 \\
Top-10 phenotype vote & \textbf{0.023151} & \textbf{0.037709} & \textbf{0.126567} & 0.022291 & \textbf{0.054040} & 0.131236 \\
Degree + PageRank consensus & 0.012066 & 0.025059 & 0.102006 & 0.012872 & 0.027815 & 0.114993 \\
Vote + degree + PageRank & 0.016646 & 0.028185 & 0.108555 & 0.021107 & 0.047429 & 0.138259 \\
Top-10 vote + degree + PageRank & 0.019102 & 0.032285 & 0.112770 & \textbf{0.022670} & 0.045184 & \textbf{0.139093} \\
\bottomrule
\end{tabular}
\end{table}

\begin{figure}[htbp]
\centering
\includegraphics[width=0.90\textwidth]{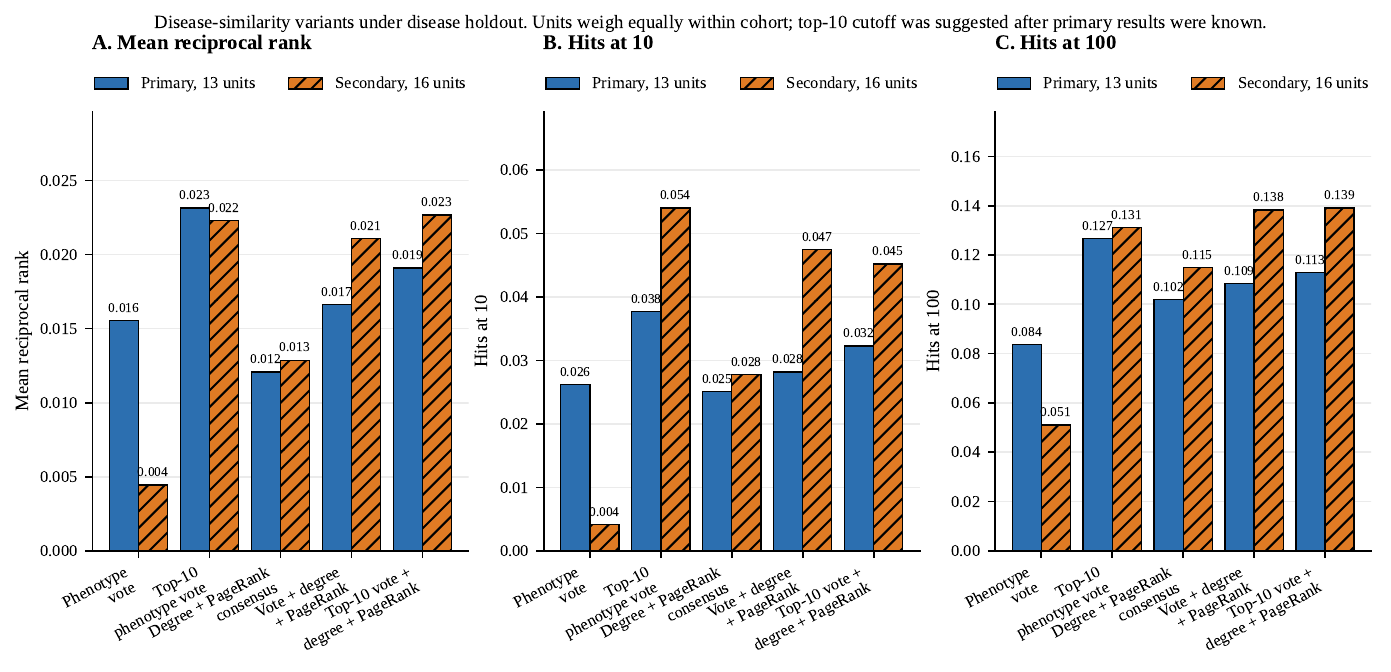}
\caption{Top-10 phenotype-similarity voting was the strongest similarity variant on primary mean reciprocal rank, with mixed secondary maxima. This figure visualizes Supplementary Table~\ref{tab:similarity-variants} for disease-holdout gene ranking. Primary means the 13 main units with at least 50 withheld associations, at least 10 background context edges, and withheld associations equal to at most 5\% of the supervision gene list. Secondary means 16 additional units with 20 to 49 withheld associations, fewer than 10 context edges, or both. Panels A, B, and C show mean reciprocal rank (MRR), filtered Hits at 10, and filtered Hits at 100 for the primary and secondary cohorts. MRR averages $1/\mathrm{rank}$ over true genes within each disease. Filtered Hits at 10 and 100 are the shares of true genes ranked 10 or better and 100 or better after other true target genes are removed while each gene is graded; ties count against the graded gene. Higher is better in every panel. Values average disease units equally within each cohort. Phenotype-similarity voting lets retained training diseases vote for known genes weighted by phenotype similarity to the target, and the top-10 variant uses only the ten most similar retained training diseases. Degree means gene popularity, PageRank means personalized PageRank diffusion, and combined variants equally average percentile ranks. The top-10 cutoff was suggested after the primary results were known, so top-10 results require confirmation on new diseases.}
\label{fig:app-similarity-variants}
\end{figure}

Supplementary Figure~\ref{fig:app-similarity-variants} visualizes these values.

Phenotype-similarity voting was also evaluated in seen-disease completion for Parkinson disease and Alzheimer disease under the completion protocol in Supplementary Table~\ref{tab:temporal-completion}. The vote used other training diseases and the target phenotype profile, and the top-10 variant used the ten most phenotype-similar other diseases. Hidden associations were used only for grading. Similarity voting did not exceed BioPathNet or supervision counting in either disease. Top-10 voting improved over full voting and tied BioPathNet and counting on Parkinson Hits at 10, but it trailed both methods on mean reciprocal rank and Hits at 100 in both diseases (Supplementary Table~\ref{tab:completion-similarity}).

\begin{table}[htbp]
\centering
\footnotesize
\caption{Disease-similarity voting did not lead seen-disease completion in Parkinson disease or Alzheimer disease. Completion retained most of each disease profile in training and hid 5\% of associations for grading, with 339 hidden Parkinson associations and 621 hidden Alzheimer associations. All methods ranked the same 17,448 candidate genes under the retained-positive filter, with other test positives as competitors and pessimistic ties, meaning ties count against the graded gene. Mean reciprocal rank (MRR) averages $1/\mathrm{rank}$ over hidden true associations, so higher is better. Hits at 10 and Hits at 100 are recovered counts written as recovered/hidden, for example 10/339 means 10 of 339 hidden associations ranked 10 or better. Counting scores supervision frequency, ensemble combines gradient boosting, matrix factorization, and phenotype-similarity voting, phenotype vote lets other training diseases vote for known genes weighted by phenotype similarity to the target, and top-10 phenotype vote uses only the ten most phenotype-similar other training diseases. Bold marks the highest value within each disease and metric, and all tied highest values are bold.}
\label{tab:completion-similarity}
\begin{tabular}{@{}l l r r r@{}}
\toprule
Disease & Method & MRR & Hits@10 & Hits@100 \\
\midrule
Parkinson & BioPathNet & \textbf{0.018870} & \textbf{10/339} & \textbf{100/339} \\
 & Counting & 0.014838 & \textbf{10/339} & 69/339 \\
 & Ensemble & 0.012072 & \textbf{10/339} & 31/339 \\
 & Phenotype vote & 0.009298 & 4/339 & 24/339 \\
 & Top-10 phenotype vote & 0.010692 & \textbf{10/339} & 25/339 \\
\midrule
Alzheimer & BioPathNet & \textbf{0.010610} & \textbf{10/621} & \textbf{100/621} \\
 & Counting & 0.009744 & \textbf{10/621} & 89/621 \\
 & Ensemble & 0.006759 & 5/621 & 48/621 \\
 & Phenotype vote & 0.006102 & 5/621 & 36/621 \\
 & Top-10 phenotype vote & 0.006232 & 8/621 & 46/621 \\
\bottomrule
\end{tabular}
\end{table}

\begin{figure}[htbp]
\centering
\includegraphics[width=0.90\textwidth]{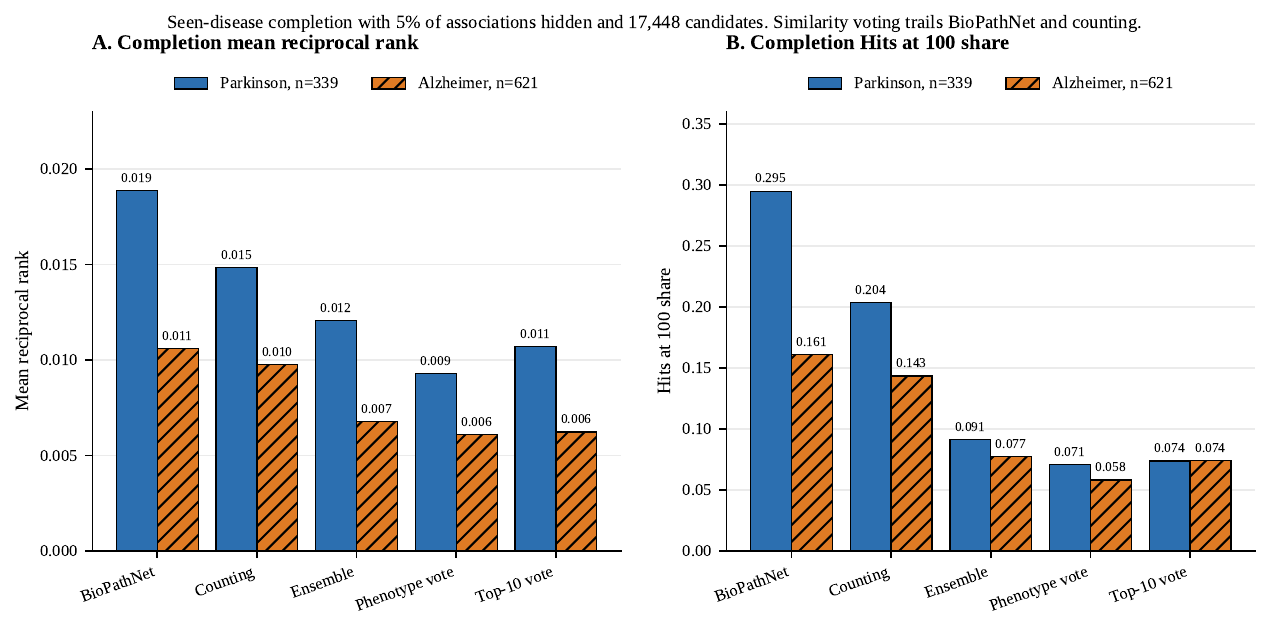}
\caption{Disease-similarity voting trailed BioPathNet and supervision counting in seen-disease completion. This figure visualizes Supplementary Table~\ref{tab:completion-similarity}. Completion retained most of each Parkinson or Alzheimer disease profile in training and hid 5\% of associations for grading, with 339 hidden Parkinson associations and 621 hidden Alzheimer associations. All methods ranked the same 17,448 candidate genes under the retained-positive filter, with other test positives as competitors and pessimistic ties, meaning ties count against the graded gene. Panel A shows mean reciprocal rank (MRR), the average of $1/\mathrm{rank}$ over hidden true associations. Panel B shows Hits at 100 share, meaning the share of hidden associations ranked 100 or better; this share is the count in Supplementary Table~\ref{tab:completion-similarity} divided by 339 for Parkinson disease or 621 for Alzheimer disease. Higher is better in both panels. Counting scores supervision frequency, ensemble combines gradient boosting, matrix factorization, and phenotype-similarity voting, phenotype vote lets other training diseases vote for known genes weighted by phenotype similarity to the target, and top-10 phenotype vote uses only the ten most phenotype-similar other training diseases.}
\label{fig:app-completion-similarity}
\end{figure}

Supplementary Figure~\ref{fig:app-completion-similarity} visualizes these values.

\section{Edge accounting and compute}
\label{app:edge-accounting}

Supplementary Table~\ref{tab:edge-accounting} lists the distribution of the 21,813,816 OptimusKG version 2.0 source edges. Kept background edges are the 1,431,945 edges in the reduced background graph. The supervision pool is the 191,953 recorded disease-gene associations in the selected disease scope. Omitted anatomy-gene edges are the 8,787,955 ANA-GEN edges. Other omitted edges comprise the remaining source edges, including 9,542,821 disease-gene edges outside the selected disease scope. Relation labels use three-letter type codes, for example DIS for disease, GEN for gene, PHE for phenotype, DRG for drug, and ANA for anatomy. Two grouped rows keep the table compact. The hierarchy row groups BPO-BPO, CCO-CCO, MFN-MFN, PHE-PHE, and PWY-PWY. The exposure row groups EXP-BPO, EXP-CCO, EXP-DIS, EXP-EXP, EXP-GEN, EXP-MFN, and DRG-BPO. Grouped counts are sums over their member labels. Each source label is assigned to one row, either separately or within a grouped row.

\begin{table}[htbp]
\centering
\footnotesize
\scriptsize
\caption{OptimusKG version 2.0 source edges are distributed among the kept background graph, supervision pool, omitted anatomy-gene edges, and other omitted edges. Each row is one relation label, except for two grouped rows whose member labels are listed in the text. Relation labels join three-letter item-type codes with a hyphen: ANA means anatomy, BPO means Gene Ontology biological process, CCO means Gene Ontology cellular component, DIS means disease, DRG means drug, GEN means gene, MFN means Gene Ontology molecular function, PHE means phenotype, and PWY means Reactome pathway. For example, ANA-GEN means anatomy-gene edges and DIS-GEN means disease-gene edges. Source is the number of edges with that label in OptimusKG version 2.0. Kept is the number retained in the reduced background graph. Supervision is the number placed in the separate disease-gene label pool. ANA-GEN omitted is the number omitted as anatomy-gene edges. Other omitted is every remaining source edge in that row. Each row sums across Kept, Supervision, ANA-GEN omitted, and Other omitted to Source. The total row includes each source label once, and its bold values are totals, not best values.}
\label{tab:edge-accounting}
\setlength{\tabcolsep}{4pt}
\begin{tabular}{@{}l r r r r r@{}}
\toprule
\textbf{Relation label} & \textbf{Source} & \textbf{Kept} & \textbf{Supervision} & \textbf{ANA-GEN omitted} & \textbf{Other omitted} \\
\midrule
ANA-ANA & 17,082 & 0 & 0 & 0 & 17,082 \\
ANA-GEN & 8,787,955 & 0 & 0 & 8,787,955 & 0 \\
BPO-GEN & 158,410 & 147,477 & 0 & 0 & 10,933 \\
CCO-GEN & 105,309 & 94,150 & 0 & 0 & 11,159 \\
DIS-DIS & 44,215 & 1,125 & 0 & 0 & 43,090 \\
DIS-GEN & 9,734,774 & 0 & 191,953 & 0 & 9,542,821 \\
DIS-PHE & 157,144 & 11,850 & 0 & 0 & 145,294 \\
DRG-DIS & 70,380 & 1,853 & 0 & 0 & 68,527 \\
DRG-DRG & 1,345,376 & 0 & 0 & 0 & 1,345,376 \\
DRG-GEN & 20,694 & 5,310 & 0 & 0 & 15,384 \\
DRG-PHE & 13,758 & 0 & 0 & 0 & 13,758 \\
GEN-GEN & 327,924 & 275,220 & 0 & 0 & 52,704 \\
MFN-GEN & 90,933 & 82,362 & 0 & 0 & 8,571 \\
PHE-GEN & 793,279 & 768,844 & 0 & 0 & 24,435 \\
PWY-GEN & 46,977 & 43,754 & 0 & 0 & 3,223 \\
Hierarchy labels grouped & 89,401 & 0 & 0 & 0 & 89,401 \\
Exposure plus DRG-BPO, grouped & 10,205 & 0 & 0 & 0 & 10,205 \\
\midrule
\textbf{Total} & \textbf{21,813,816} & \textbf{1,431,945} & \textbf{191,953} & \textbf{8,787,955} & \textbf{11,401,963} \\
\bottomrule
\end{tabular}
\end{table}

\begin{figure}[htbp]
\centering
\includegraphics[width=0.90\textwidth]{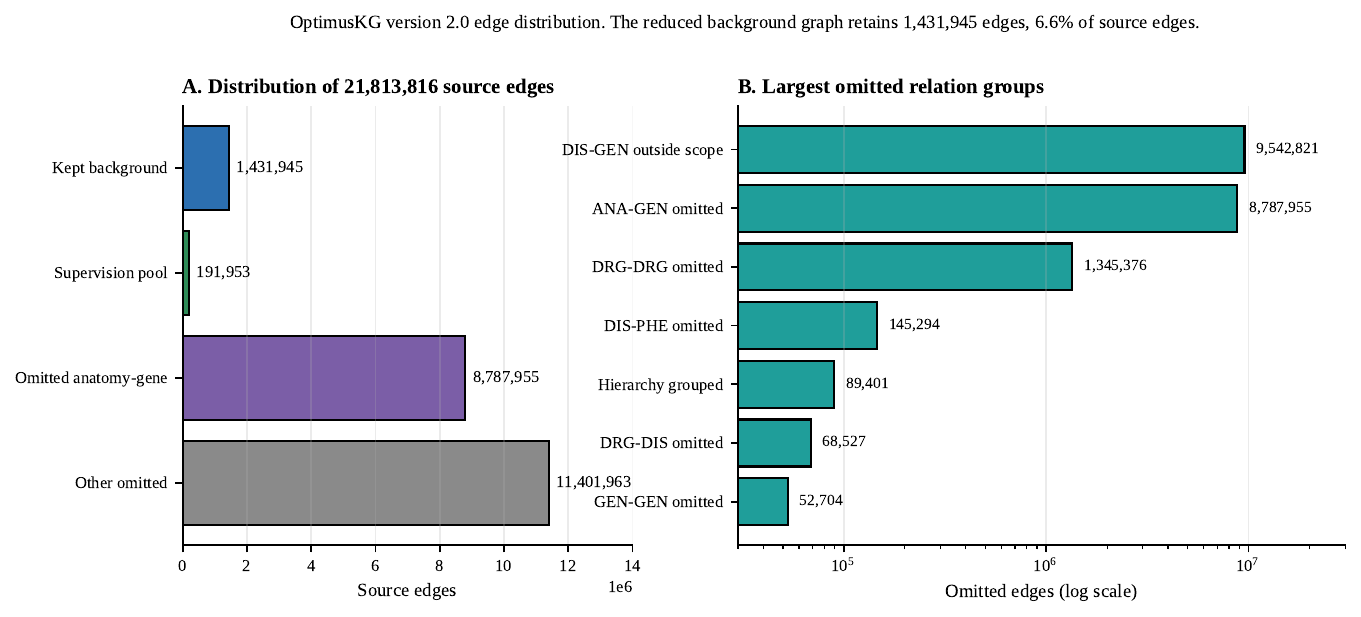}
\caption{Most OptimusKG version 2.0 source edges were omitted from the reduced benchmark graph. This figure visualizes Supplementary Table~\ref{tab:edge-accounting}. Panel A distributes all 21,813,816 source edges among the kept background graph, the separate supervision pool of disease-gene labels, omitted anatomy-gene edges, and other omitted edges. Panel B shows the largest omitted relation groups on a logarithmic scale, so equal horizontal distances mean equal fold changes. Relation labels join three-letter item-type codes: ANA means anatomy, DIS means disease, DRG means drug, GEN means gene, and PHE means phenotype; for example, DIS-GEN means disease-gene edges and ANA-GEN means anatomy-gene edges. The kept background graph contains 1,431,945 edges, which is 6.6\% of the source graph by edge count.}
\label{fig:app-edge-accounting}
\end{figure}

Supplementary Figure~\ref{fig:app-edge-accounting} visualizes these values.

Compute facts are limited to logged values. BioPathNet primary training time was logged per unit. For seed 1337, the 13 primary units summed to 86,420.5 seconds, about 24.0 hours, with per-unit times from 3,909 to 8,676 seconds. The three primary seeds summed to about 72.6 hours of training in total. The 16 secondary units, run with one seed, summed to 133,145.3 seconds, about 37.0 hours. Hardware model and dollar cost for these wave runs were not recorded in the run logs, so neither is stated here. The rev71 ensemble checks, meaning the unpruned primary rerun and the frozen secondary run across 29 units in total, took 48 minutes 44 seconds of wall time on central processing unit workers, with 2 workers running at a time. That ensemble time covers only those rev71 checks. It does not cover the original ensemble development, the calibrated training-disease-selection analyses, or any BioPathNet training.

\clearpage
\section*{Supplementary Tables}
\scriptsize
\renewcommand{\arraystretch}{0.92}

\begin{figure}[htbp]
\centering
\includegraphics[width=0.90\textwidth]{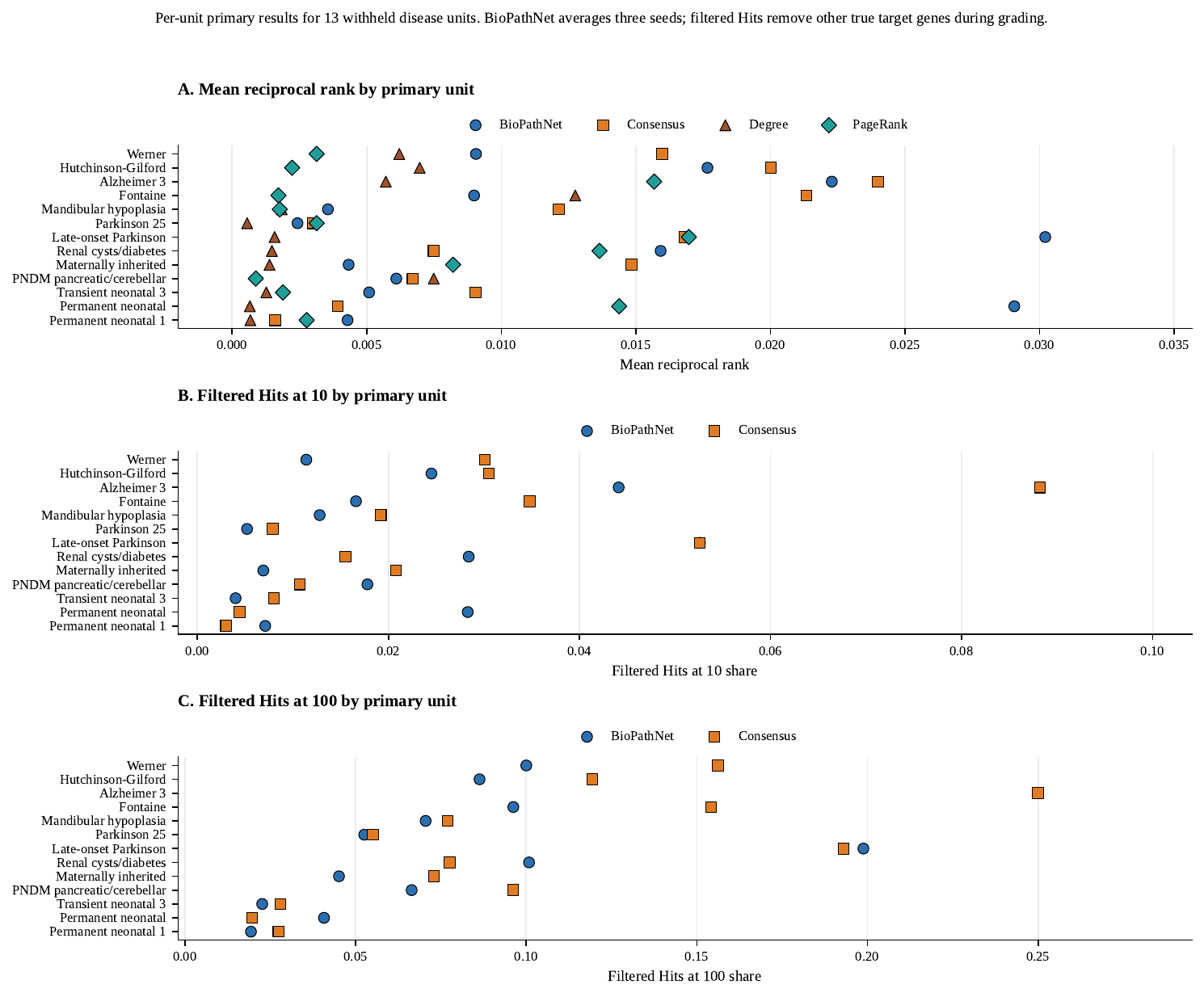}
\caption{Consensus exceeded BioPathNet on many primary units, while BioPathNet led on late-onset Parkinson disease and permanent neonatal diabetes mellitus. This figure visualizes the per-unit values in Supplementary Table~\ref{tab:supp-per-unit}. The task is disease-holdout gene ranking for the 13 primary units, which had at least 50 withheld associations, at least 10 background context edges, and withheld associations equal to at most 5\% of the supervision gene list. Panel A shows mean reciprocal rank (MRR) for BioPathNet, consensus, degree, and personalized PageRank. MRR averages $1/\mathrm{rank}$ over true genes within each disease, so higher is better. Degree means gene popularity, personalized PageRank means diffusion from the target disease, and consensus equally averages their percentile ranks. Panels B and C show filtered Hits at 10 and Hits at 100 for BioPathNet and consensus. Filtered Hits are the shares of true genes ranked 10 or better and 100 or better after other true target genes are removed while each gene is graded; false candidates stay and ties count against the graded gene. BioPathNet values average three random seeds per unit; degree, PageRank, and consensus are deterministic.}
\label{fig:supp-s1}
\end{figure}

Supplementary Figure~\ref{fig:supp-s1} visualizes these values.

\tiny
\setlength{\tabcolsep}{1.5pt}
\begin{longtable}{@{}p{2.3cm} r r r r r r r r r@{}}
\caption{Per-unit primary disease-holdout results are reported for the 13 primary units. Primary units had at least 50 withheld associations, at least 10 background context edges, and withheld associations equal to at most 5\% of the supervision gene list. The identifier in parentheses under each disease name is its Mondo disease identifier, not a result. The $n$ column is the number of withheld test associations graded for that unit. Mean reciprocal rank (MRR) averages $1/\mathrm{rank}$ over true genes within the unit, so higher is better. Filtered Hits at 10 and Hits at 100 are the shares of true genes ranked 10 or better and 100 or better after other true target genes are removed while each gene is graded; false candidates stay and ties count against the graded gene. Degree means gene popularity, PageRank means personalized PageRank diffusion from the target disease, and consensus equally averages their percentile ranks. BioPathNet values average three random seeds; degree, PageRank, and consensus are deterministic. Bold marks the highest value within each unit and metric group, and all tied highest values are bold.}\label{tab:supp-per-unit}\\
\toprule
\textbf{Unit} & \textbf{$n$} & \multicolumn{4}{c}{\textbf{Mean reciprocal rank}} & \multicolumn{2}{c}{\textbf{Hits at 10}} & \multicolumn{2}{c}{\textbf{Hits at 100}} \\
 & & \textbf{BioPathNet} & \textbf{Consensus} & \textbf{Degree} & \textbf{PageRank} & \textbf{BioPathNet} & \textbf{Consensus} & \textbf{BioPathNet} & \textbf{Consensus} \\
\midrule
\endfirsthead
\toprule
\textbf{Unit} & \textbf{$n$} & \multicolumn{4}{c}{\textbf{Mean reciprocal rank}} & \multicolumn{2}{c}{\textbf{Hits at 10}} & \multicolumn{2}{c}{\textbf{Hits at 100}} \\
 & & \textbf{BioPathNet} & \textbf{Consensus} & \textbf{Degree} & \textbf{PageRank} & \textbf{BioPathNet} & \textbf{Consensus} & \textbf{BioPathNet} & \textbf{Consensus} \\
\midrule
\endhead
Werner syndrome\newline (MONDO:0010196) & 730 & 0.00906 & \textbf{0.01598} & 0.00621 & 0.00314 & 0.0114 & \textbf{0.0301} & 0.1000 & \textbf{0.1562} \\
Hutchinson-Gilford progeria\newline (MONDO:0008310) & 394 & 0.01766 & \textbf{0.02001} & 0.00697 & 0.00223 & 0.0245 & \textbf{0.0305} & 0.0863 & \textbf{0.1193} \\
Alzheimer disease 3\newline (MONDO:0011913) & 68 & 0.02228 & \textbf{0.02399} & 0.00571 & 0.01568 & 0.0441 & \textbf{0.0882} & \textbf{0.2500} & \textbf{0.2500} \\
Fontaine progeroid syndrome\newline (MONDO:0012853) & 201 & 0.00899 & \textbf{0.02134} & 0.01275 & 0.00172 & 0.0166 & \textbf{0.0348} & 0.0962 & \textbf{0.1542} \\
Mandibular hypoplasia-deafness-progeroid syndrome\newline (MONDO:0014157) & 52 & 0.00356 & \textbf{0.01213} & 0.00184 & 0.00177 & 0.0128 & \textbf{0.0192} & 0.0705 & \textbf{0.0769} \\
Parkinson disease 25, autosomal recessive\newline (MONDO:0957576) & 127 & 0.00243 & 0.00301 & 0.00056 & \textbf{0.00314} & 0.0052 & \textbf{0.0079} & 0.0525 & \textbf{0.0551} \\
Late-onset Parkinson disease\newline (MONDO:0008199) & 57 & \textbf{0.03021} & 0.01680 & 0.00158 & 0.01697 & \textbf{0.0526} & \textbf{0.0526} & \textbf{0.1988} & 0.1930 \\
Renal cysts and diabetes\newline (MONDO:0007669) & 258 & \textbf{0.01592} & 0.00749 & 0.00148 & 0.01365 & \textbf{0.0284} & 0.0155 & \textbf{0.1008} & 0.0775 \\
Maternally-inherited diabetes and deafness\newline (MONDO:0010785) & 96 & 0.00433 & \textbf{0.01484} & 0.00139 & 0.00821 & 0.0069 & \textbf{0.0208} & 0.0451 & \textbf{0.0729} \\
Permanent neonatal diabetes mellitus with pancreatic and cerebellar agenesis\newline (MONDO:0012192) & 281 & 0.00610 & 0.00671 & \textbf{0.00749} & 0.00088 & \textbf{0.0178} & 0.0107 & 0.0664 & \textbf{0.0961} \\
Diabetes mellitus transient neonatal 3\newline (MONDO:0012522) & 251 & 0.00509 & \textbf{0.00905} & 0.00127 & 0.00189 & 0.0040 & \textbf{0.0080} & 0.0226 & \textbf{0.0279} \\
Permanent neonatal diabetes mellitus\newline (MONDO:0100164) & 459 & \textbf{0.02906} & 0.00392 & 0.00066 & 0.01438 & \textbf{0.0283} & 0.0044 & \textbf{0.0407} & 0.0196 \\
Permanent neonatal diabetes mellitus 1\newline (MONDO:0100165) & 329 & \textbf{0.00429} & 0.00160 & 0.00068 & 0.00277 & \textbf{0.0071} & 0.0030 & 0.0193 & \textbf{0.0274} \\
\bottomrule
\end{longtable}

\small
\tiny
\begin{longtable}{@{}p{3.4cm} p{11.6cm}@{}}
\caption{The withheld disease clusters contain 30 member diseases in total. Twenty-nine members were evaluated disease-holdout units: 13 primary units, the main cohort with at least 50 withheld associations, at least 10 background context edges, and withheld associations equal to at most 5\% of the supervision gene list; and 16 secondary units, with 20 to 49 withheld associations, fewer than 10 context edges, or both. Alzheimer disease 18 was a withheld mate only and was not evaluated. Diseases in the same cluster had their supervision withheld together, so cluster units are not independent. Singletons belong to no multi-disease family cluster, but they were co-withheld as one group. The table lists cluster membership only and contains no performance values, so no value is bold.}\label{tab:supp-clusters}\\
\toprule
\textbf{Cluster} & \textbf{Member diseases} \\
\midrule
\endfirsthead
\toprule
\textbf{Cluster} & \textbf{Member diseases} \\
\midrule
\endhead
Progeria & Werner syndrome; atypical Werner syndrome; Hutchinson-Gilford progeria syndrome; LMNA-related cardiocutaneous progeria syndrome; Fontaine progeroid syndrome; skin aging \\
Familial Alzheimer & Familial Alzheimer disease; early-onset autosomal dominant Alzheimer disease; Alzheimer disease 3; Alzheimer disease type 1; Alzheimer disease 18 (withheld mate only, not evaluated) \\
Parkinson & Juvenile Parkinson disease; young-onset Parkinson disease; late-onset Parkinson disease; Parkinson disease 25, autosomal recessive \\
Maturity-onset diabetes of the young & Maturity-onset diabetes of the young; renal cysts and diabetes syndrome \\
Neonatal diabetes & Permanent neonatal diabetes mellitus with pancreatic and cerebellar agenesis; diabetes mellitus transient neonatal 3; transient neonatal diabetes mellitus; diabetes mellitus transient neonatal 2; diabetes mellitus permanent neonatal 4; permanent neonatal diabetes mellitus; permanent neonatal diabetes mellitus 1 \\
Singletons & Mandibular hypoplasia-deafness-progeroid syndrome; maternally-inherited diabetes and deafness; Nestor-Guillermo progeria syndrome; acroosteolysis keloid-like syndrome; Ehlers-Danlos syndrome, progeroid type; progeroid features-hepatocellular carcinoma predisposition \\
\bottomrule
\end{longtable}


\begin{thebibliography}{99}
\bibitem{moreau2012} Moreau Y, Tranchevent LC. Computational tools for prioritizing candidate genes: boosting disease gene discovery. \textit{Nature Reviews Genetics} 13:523 to 536, 2012. \doi{10.1038/nrg3253}.
\bibitem{piro2012} Piro RM, Di Cunto F. Computational approaches to disease-gene prediction: rationale, classification and successes. \textit{FEBS Journal} 279:678 to 696, 2012. \doi{10.1111/j.1742-4658.2012.08471.x}.
\bibitem{goh2007} Goh KI, Cusick ME, Valle D, Childs B, Vidal M, Barab\'{a}si AL. The human disease network. \textit{Proceedings of the National Academy of Sciences} 104:8685 to 8690, 2007. \doi{10.1073/pnas.0701361104}.
\bibitem{barabasi2011} Barab\'{a}si AL, Gulbahce N, Loscalzo J. Network medicine: a network-based approach to human disease. \textit{Nature Reviews Genetics} 12:56 to 68, 2011. \doi{10.1038/nrg2918}.
\bibitem{menche2015} Menche J, Sharma A, Kitsak M, Ghiassian SD, Vidal M, Loscalzo J, Barab\'{a}si AL. Uncovering disease-disease relationships through the incomplete interactome. \textit{Science} 347:1257601, 2015. \doi{10.1126/science.1257601}.
\bibitem{guney2016} Guney E, Menche J, Vidal M, Barab\'{a}si AL. Network-based in silico drug efficacy screening. \textit{Nature Communications} 7:10331, 2016. \doi{10.1038/ncomms10331}.
\bibitem{himmelstein2017} Himmelstein DS, Lizee A, Hessler C, Brueggeman L, Chen SL, Hadley D, Green A, Khankhanian P, Baranzini SE. Systematic integration of biomedical knowledge prioritizes drugs for repurposing. \textit{eLife} 6:e26726, 2017. \doi{10.7554/eLife.26726}.
\bibitem{chandak2023} Chandak P, Huang K, Zitnik M. Building a knowledge graph to enable precision medicine. \textit{Scientific Data} 10:67, 2023. \doi{10.1038/s41597-023-01960-3}.
\bibitem{vittor2026} Vittor L, Noori A, Arango I, Polonuer J, Rodriques S, White A, Clifton DA, Zitnik M. OptimusKG: unifying biomedical knowledge in a modern multimodal graph. \textit{Scientific Data}, 2026. \doi{10.1038/s41597-026-08302-z}. Dataset \doi{10.7910/DVN/IYNGEV}.
\bibitem{robinson2008hpo} Robinson PN, K\"{o}hler S, Bauer S, et al. The Human Phenotype Ontology: a tool for annotating and analyzing human hereditary disease. \textit{American Journal of Human Genetics} 83:610 to 615, 2008. \doi{10.1016/j.ajhg.2008.09.017}.
\bibitem{kohler2009} K\"{o}hler S, Schulz MH, Krawitz P, et al. Clinical diagnostics in human genetics with semantic similarity searches in ontologies. \textit{American Journal of Human Genetics} 85:457 to 464, 2009. \doi{10.1016/j.ajhg.2009.09.003}.
\bibitem{hoehndorf2011} Hoehndorf R, Schofield PN, Gkoutos GV. PhenomeNET: a whole-phenome approach to disease gene discovery. \textit{Nucleic Acids Research} 39:e119, 2011. \doi{10.1093/nar/gkr538}.
\bibitem{smedley2015} Smedley D, Jacobsen JOB, J\"{a}ger M, et al. Next-generation diagnostics and disease-gene discovery with the Exomiser. \textit{Nature Protocols} 10:2004 to 2015, 2015. \doi{10.1038/nprot.2015.124}.
\bibitem{natarajan2014} Natarajan N, Dhillon IS. Inductive matrix completion for predicting gene-disease associations. \textit{Bioinformatics} 30:i60 to i68, 2014. \doi{10.1093/bioinformatics/btu269}.
\bibitem{koren2009} Koren Y, Bell R, Volinsky C. Matrix factorization techniques for recommender systems. \textit{Computer} 42:30 to 37, 2009. \doi{10.1109/MC.2009.263}.
\bibitem{kohler2008walk} K\"{o}hler S, Bauer S, Horn D, Robinson PN. Walking the interactome for prioritization of candidate disease genes. \textit{American Journal of Human Genetics} 82:949 to 958, 2008. \doi{10.1016/j.ajhg.2008.02.013}.
\bibitem{vanunu2010} Vanunu O, Magger O, Ruppin E, Shlomi T, Sharan R. Associating genes and protein complexes with disease via network propagation. \textit{PLoS Computational Biology} 6:e1000641, 2010. \doi{10.1371/journal.pcbi.1000641}.
\bibitem{cowen2017} Cowen L, Ideker T, Raphael BJ, Sharan R. Network propagation: a universal amplifier of genetic associations. \textit{Nature Reviews Genetics} 18:551 to 562, 2017. \doi{10.1038/nrg.2017.38}.
\bibitem{erten2011} Erten S, Bebek G, Ewing RM, Koyut\"{u}rk M. DADA: degree-aware algorithms for network-based disease gene prioritization. \textit{BioData Mining} 4:19, 2011. \doi{10.1186/1756-0381-4-19}.
\bibitem{picartarmada2019} Picart-Armada S, Barrett SJ, Will\'{e} DR, Perera-Lluna A, Gutteridge A, Dessailly BH. Benchmarking network propagation methods for disease gene identification. \textit{PLoS Computational Biology} 15:e1007276, 2019. \doi{10.1371/journal.pcbi.1007276}.
\bibitem{bornigen2012} B\"{o}rnigen D, Tranchevent LC, Bonachela-Capdevila F, Devriendt K, De Moor B, De Causmaecker P, Moreau Y. An unbiased evaluation of gene prioritization tools. \textit{Bioinformatics} 28:3081 to 3088, 2012. \doi{10.1093/bioinformatics/bts581}.
\bibitem{fine2019} Fine RS, Pers TH, Amariuta T, Raychaudhuri S, Hirschhorn JN. Benchmarker: an unbiased, association-data-driven strategy to evaluate gene prioritization algorithms. \textit{American Journal of Human Genetics} 104:1025 to 1039, 2019. \doi{10.1016/j.ajhg.2019.03.027}.
\bibitem{kipf2017} Kipf TN, Welling M. Semi-supervised classification with graph convolutional networks. \textit{International Conference on Learning Representations}, 2017. arXiv:1609.02907.
\bibitem{hamilton2017} Hamilton WL, Ying R, Leskovec J. Inductive representation learning on large graphs. \textit{Advances in Neural Information Processing Systems} 30:1024 to 1034, 2017.
\bibitem{schlichtkrull2018} Schlichtkrull M, Kipf TN, Bloem P, van den Berg R, Titov I, Welling M. Modeling relational data with graph convolutional networks. \textit{The Semantic Web (ESWC 2018)}, Lecture Notes in Computer Science 10843:593 to 607, 2018. \doi{10.1007/978-3-319-93417-4\_38}.
\bibitem{li2022} Li MM, Huang K, Zitnik M. Graph representation learning in biomedicine and healthcare. \textit{Nature Biomedical Engineering} 6:1353 to 1369, 2022. \doi{10.1038/s41551-022-00942-x}.
\bibitem{teru2020} Teru K, Denis E, Hamilton W. Inductive relation prediction by subgraph reasoning. \textit{Proceedings of the 37th International Conference on Machine Learning}, PMLR 119:9448 to 9457, 2020. arXiv:1911.06962.
\bibitem{zhu2021} Zhu Z, Zhang Z, Xhonneux LP, Tang J. Neural Bellman-Ford networks: a general graph neural network framework for link prediction. \textit{Advances in Neural Information Processing Systems} 34:29476 to 29490, 2021. arXiv:2106.06935.
\bibitem{hu2026} Hu EY, Oleshko S, Firmani S, Cheng H, Zhu Z, Ulmer M, Arnold M, Colom\'{e}-Tatch\'{e} M, Tang J, Xhonneux S, Marsico A. Enhancing link prediction in biomedical knowledge graphs with BioPathNet. \textit{Nature Biomedical Engineering} 10:1747 to 1769, 2026. \doi{10.1038/s41551-025-01598-z}.
\bibitem{huang2024} Huang K, Chandak P, Wang Q, Havaldar S, Vaid A, Leskovec J, Nadkarni GN, Glicksberg BS, Gehlenborg N, Zitnik M. A foundation model for clinician-centered drug repurposing. \textit{Nature Medicine} 30:3601 to 3613, 2024. \doi{10.1038/s41591-024-03233-x}.
\bibitem{akrami2020} Akrami F, Saeef MS, Zhang Q, Hu W, Li C. Realistic re-evaluation of knowledge graph completion methods: an experimental study. \textit{Proceedings of the 2020 ACM SIGMOD International Conference on Management of Data}:1995 to 2010, 2020. \doi{10.1145/3318464.3380599}.
\bibitem{safavi2020} Safavi T, Koutra D. CoDEx: a comprehensive knowledge graph completion benchmark. \textit{Proceedings of the 2020 Conference on Empirical Methods in Natural Language Processing}:8328 to 8350, 2020. \doi{10.18653/v1/2020.emnlp-main.669}.
\bibitem{sun2020} Sun Z, Vashishth S, Sanyal S, Talukdar P, Yang Y. A re-evaluation of knowledge graph completion methods. \textit{Proceedings of the 58th Annual Meeting of the Association for Computational Linguistics}:5516 to 5522, 2020. \doi{10.18653/v1/2020.acl-main.489}.
\bibitem{celebi2019} Celebi R, Uyar H, Yasar E, Gumus O, Dikenelli O, Dumontier M. Evaluation of knowledge graph embedding approaches for drug-drug interaction prediction in realistic settings. \textit{BMC Bioinformatics} 20:726, 2019. \doi{10.1186/s12859-019-3284-5}.
\bibitem{alshahrani2021} Alshahrani M, Thafar MA, Essack M. Application and evaluation of knowledge graph embeddings in biomedical data. \textit{PeerJ Computer Science} 7:e341, 2021. \doi{10.7717/peerj-cs.341}.
\bibitem{zhang2025} Zhang Y, Xiang J, Li J. Denoising self-supervised learning for disease-gene association prediction. \textit{BMC Bioinformatics} 26:260, 2025. \doi{10.1186/s12859-025-06281-3}.
\bibitem{briere2026} Bri\`{e}re G, Stosskopf T, Loire B, Baudot A. Benchmarking the impact of data leakage on the performance of knowledge graph embedding models for biomedical link prediction. \textit{Bioinformatics} 42:btag608, 2026. \doi{10.1093/bioinformatics/btag608}.
\bibitem{kaufman2012} Kaufman S, Rosset S, Perlich C, Stitelman O. Leakage in data mining: formulation, detection, and avoidance. \textit{ACM Transactions on Knowledge Discovery from Data} 6, Article 15, 2012. \doi{10.1145/2382577.2382579}.
\bibitem{kapoor2023} Kapoor S, Narayanan A. Leakage and the reproducibility crisis in machine-learning-based science. \textit{Patterns} 4:100804, 2023. \doi{10.1016/j.patter.2023.100804}.
\bibitem{vasilevsky2026} Vasilevsky NA, Toro S, Matentzoglu N, et al. Mondo: integrating disease terminology across communities. \textit{Genetics} 232:iyaf215, 2026. \doi{10.1093/genetics/iyaf215}.
\bibitem{ashburner2000} Ashburner M, Ball CA, Blake JA, et al. Gene Ontology: tool for the unification of biology. \textit{Nature Genetics} 25:25 to 29, 2000. \doi{10.1038/75556}.
\bibitem{jassal2020} Jassal B, Matthews L, Viteri G, et al. The Reactome pathway knowledgebase. \textit{Nucleic Acids Research} 48:D498 to D503, 2020. \doi{10.1093/nar/gkz1031}.
\bibitem{yang2015} Yang B, Yih WT, He X, Gao J, Deng L. Embedding entities and relations for learning and inference in knowledge bases. \textit{International Conference on Learning Representations}, 2015. arXiv:1412.6575.
\bibitem{corso2020} Corso G, Cavalleri L, Beaini D, Li\`{o} P, Veli\v{c}kovi\'{c} P. Principal neighbourhood aggregation for graph nets. \textit{Advances in Neural Information Processing Systems} 33:13260 to 13271, 2020.
\bibitem{kingma2015} Kingma DP, Ba J. Adam: a method for stochastic optimization. \textit{International Conference on Learning Representations}, 2015. arXiv:1412.6980.
\bibitem{page1999} Page L, Brin S, Motwani R, Winograd T. The PageRank citation ranking: bringing order to the web. Stanford InfoLab Technical Report 1999-66, 1999.
\bibitem{wilcoxon1945} Wilcoxon F. Individual comparisons by ranking methods. \textit{Biometrics Bulletin} 1:80 to 83, 1945. \doi{10.2307/3001968}.
\bibitem{friedman2001} Friedman JH. Greedy function approximation: a gradient boosting machine. \textit{Annals of Statistics} 29:1189 to 1232, 2001. \doi{10.1214/aos/1013203451}.
\bibitem{pedregosa2011} Pedregosa F, Varoquaux G, Gramfort A, et al. Scikit-learn: machine learning in Python. \textit{Journal of Machine Learning Research} 12:2825 to 2830, 2011.
\bibitem{mountjoy2021} Mountjoy E, Schmidt EM, Carmona M, et al. An open approach to systematically prioritize causal variants and genes at all published human GWAS trait-associated loci. \textit{Nature Genetics} 53:1527 to 1533, 2021. \doi{10.1038/s41588-021-00945-5}.
\bibitem{ghoussaini2021} Ghoussaini M, Mountjoy E, Carmona M, et al. Open Targets Genetics: systematic identification of trait-associated genes using large-scale genetics and functional genomics. \textit{Nucleic Acids Research} 49:D1311 to D1320, 2021. \doi{10.1093/nar/gkaa840}.
\bibitem{ochoa2021} Ochoa D, Hercules A, Carmona M, et al. Open Targets Platform: supporting systematic drug-target identification and prioritisation. \textit{Nucleic Acids Research} 49:D1302 to D1310, 2021. \doi{10.1093/nar/gkaa1027}.
\end{thebibliography}
\end{document}